\documentclass[%
superscriptaddress,
 bibnotes,
 amsmath,amssymb,
aps,
 prl, 
eprint,
floatfix,
reprint,
twocolumn]{revtex4-2}
\usepackage{graphicx,xcolor}
\definecolor{darkblue}{RGB}{0,0,150}
\definecolor{nightblue}{RGB}{0,0,100}
\usepackage[utf8]{inputenc}
\usepackage{mathrsfs,dsfont,mathtools}
\usepackage{appendix}
\usepackage{booktabs}
\usepackage{amsmath}

\usepackage{array}[=2016-10-06]
\usepackage{multirow}
\usepackage{makecell}
\usepackage{amssymb}

\newcommand{\yes}{\(\checkmark\)}
\newcommand{\no}{}

\newcommand{\refsub}[2]{\hyperref[#1]{\ref*{#1}#2}}

\usepackage{dcolumn}
\usepackage{bm}
\usepackage[
colorlinks,
citecolor=darkblue,
linkcolor=darkblue,
urlcolor=nightblue]{hyperref}

\usepackage[english]{babel}
\usepackage[babel,kerning=true,spacing=true]{microtype}

\renewcommand{\Re}{\mathrm{Re}\,}
\renewcommand{\Im}{\mathrm{Im}\,}

\definecolor{DarkRed}{RGB}{100,0,0}
\definecolor{LightGreen}{RGB}{000,50,0}

\begin{document}

\title{
The Non-Abelian Quantum Geometry of the Intrinsic Spin Hall Effect
}

\author{Diana Golovanova} 
\email{diana.b.golovanova@gmail.com}
\affiliation{Department of Condensed Matter Physics, Weizmann Institute of Science, Rehovot 7610001, Israel}
\author{Binghai Yan}
\affiliation{Department of Condensed Matter Physics, Weizmann Institute of Science, Rehovot 7610001, Israel}
\affiliation{Department of Physics, The Pennsylvania State University, University Park, Pennsylvania 16802, USA}
\author{Tobias Holder}
\affiliation{School of Physics and Astronomy, Tel Aviv University, Tel Aviv, Israel}

\date{\today}

\begin{abstract}
Even though the spin Hall effect is an established means of generating spin currents, the conventional definition of spin current is not conserved. More recent formulations of a conserved spin current show gauge-dependence, are formulated for Abelian cases or applied under a set of narrow assumptions. 
Here we derive a gauge-invariant expression for the conserved spin current from a spin shift vector -- a quantum geometric quantity that captures the real-space separation between opposite spins. The general conductivity formula makes its non-Abelian structure explicit through a spin-weighted Wilczek-Zee connection, which can be reduced to earlier Abelian expressions under certain conditions. This theory is well-suited for ab initio calculations and provides a microscopic foundation to describe spin transport in all spintronic materials.
\end{abstract}

\maketitle
\paragraph{Introduction.---}
In materials exhibiting spin-orbit coupling (SOC), a longitudinal charge current generically leads to a separation of spin up and spin down electrons in the transverse direction, a phenomenon known as the spin Hall effect (SHE)~\cite{1971PhLADyakonov, PhysRevLHirsch, 2000PhRvLZhang, 2004PhRvLSinova, 2003ScienceMurakami}.
{The creation and detection of such transverse spin-polarized currents is well studied and constitutes a mature technology~\cite{jungwirth2012spin, 2021JPCMroadmap,2006condEngel, 2015RvMPSinova}.
However, no consensus has been reached regarding the seemingly simple question of what constitutes the anomalous velocity which initially separates both spin projections~\cite{2003cond.mat.Rashba, shi2006proper, 2008PhRvBZhang, 2005PhRvLShen,2005PhRvBNikolic, 2007PhRvLChudnovsky}. 
Indeed, for a very large class of materials with either Rashba or Dresselhaus SOC~\cite{2015NatMaManchon, 2022NatRPBihlmayer},
the spin current derived from the Fermi velocity is not conserved.
A suitable generalization of the SHE which includes such spin torques is complicated, with traditional derivations encountering difficulties for degenerate bands~\cite{xiao2021conserved, 2024PhRvRPan,  liu2023topological, 2024arXivMa, shitade2022spin, 2024NatCoLin}.
}

Recently, the study of the quantum geometry in Hilbert space as imposed by the ground state wavefunctions has emerged as a promising tool in the study of quantum matter~\cite{Toermae2023,Yu2025,2025RPPhJiang,Verma2025,Gao2025review}. It was also applied to the field of spin responses~\cite{2025PhRvLXiang, 2025PhRvLWang}, even though the question of spin non-conservation was omitted. 
In this letter, we perform a careful reexamination of the definition of the spin current itself~\cite{2003cond.mat.Rashba, 2008PhRvLTokatly, 2007PhRvBSonin, 2010AdPhySonin, 2014NatSRZhang}. We identify two main hurdles which need to be overcome to successfully describe the spin-Hall conductivity (SHC). Firstly, it is problematic to regulate the spin response by studying finite-momentum susceptibilities. Secondly, the usual spin polarization gives rise to a gauge-dependent conductivity.
We demonstrate that both problems originate from the fact that the anticommutator of spin and position is not gauge-covariant in the off-diagonal elements and can thus be resolved with the definition of a new spin polarization, in a straightforward generalization of the modern theory of charge polarization~\cite{Resta.Resta.2011,Vanderbilt2018Book}.
Our final formula has a quantum geometric nature and captures the non-Abelian content of the Kubo formula. It describes the intrinsic part of the SHC in the most general setting, with direct applicability to realistic materials.
We also compare our result with previous definitions presented in the literature for the conserved SHC. 
We note that our work does not touch upon boundary spin accumulation~\cite{2010PhRvBsonin, 2010JETPLKhaetskii,2025NatCoChen} or extrinsic effects like impurity scattering and additional decay mechanisms for the spin at the device edge~\cite{2006PhRvBShytov, 2005PhRvLAdagideli, 2006PhRvBGalitski, 2014PhRvLRojas}.

\paragraph{
Intrinsic Spin Hall Effect. ---}
We consider a band structure with a spin-1/2 degree of freedom, defined by the single-particle Hamiltonian $H$ with eigenstates $|n\rangle$ and the vector of Pauli matrices $\hat{s}^\alpha=\frac{\hbar}{2}\hat{\mathbf{\sigma}}^\alpha$ pointing along the $\alpha$-direction on the Bloch sphere. 
As has been discussed at length elsewhere~\cite{2003cond.mat.Rashba,shi2006proper,2008PhRvBZhang}, the so-called conventional spin current $\hat{j}^\alpha_{conv}= \frac{1}{2} \{\hat{v}, \hat{s}^\alpha\}$ is generically not conserved in materials with SOC, meaning that $\hat{j}_{conv}^\alpha$ will not capture the transport of spin by diffusive means over distances much larger than the mean free path. 
To remedy this shortcoming, a conserved spin current can be defined~\cite{shi2006proper},
\begin{equation} \label{sc_curr}
{\mathcal{J}}^\alpha_{cons}=\frac{d \bar{\mathcal {P}}^\alpha}{dt} =\frac{1}{2}\frac{d }{dt}\langle\{\hat{r}(t), \hat{s}^\alpha(t)\}\rangle ,
\end{equation}
where $\bar{\mathcal{P}}^\alpha$ is a spin polarization and the time derivative is evaluated with the understanding that $\hat{r}(t)$ and $\hat{s}^\alpha (t)$ are time dependent operators in the Heisenberg formalism. 
The conserved spin current describes the transport of spin magnetization via spin diffusion and therefore gives rise to a spin accumulation in the system in accordance with the continuity equation,
$\frac{\partial \langle \hat{s}^\alpha \rangle }{\partial t} + \operatorname{div}\hat{j}^\alpha_{conv} = \mathcal{T}^\alpha$
where $\mathcal{T}^\alpha = \langle{d s^\alpha}/{dt}\rangle=-\operatorname{div}\hat{j}^\alpha_{torq}$ is the spin torque. The sum of the spin torque current $\hat{j}_{torq}^\alpha = \tfrac{1}{2}\{ \hat{r}, \dot{\hat{s}}^\alpha \}$ and conventional spin current $\hat{j}_{conv}^\alpha$ yields the conserved current since $\hat{j}_{cons}^\alpha=\tfrac{d}{2dt}\{ \hat{r}, \hat{s}^\alpha \}=\frac{1}{2}\{ \dot{\hat{r}}, \hat{s}^\alpha \}+\frac{1}{2}\{ \hat{r}, \dot{\hat{s}}^\alpha \}$. Most importantly, it has been shown that charge current and conserved spin current obey Onsager reciprocity relations~\cite{shi2006proper, 2008PhRvBZhang, 2012PhRvLGorini},
which ties the spin conductivity to a spin force and is consistent with the existence of an inverse spin Hall effect. 

A major conceptual hurdle in the derivation of the conserved conductivity is the appearance of the position operator in Eq.~\eqref{sc_curr}, which potentially spoils the gauge invariance. 
This is immediately visible in the Kubo formula when inserting the spin current $\hat{j}_{cons}^\alpha$, which yields the SHC ($\mu\neq \nu$),
\begin{align}  \label{eq:kubo}
    \sigma^\alpha_{\mu\nu} = -\frac{ie}{2\hbar} \sum_{n\neq m}
\int_{\mathrm{BZ}}\!\! 
f_{nm} \langle n |\{\hat{s}^\alpha,\hat{r}_\mu\} |m \rangle \langle m|  \hat{r}_\nu | n \rangle 
\end{align}
where $\int_{\bm{k}}=\int \mathrm{d} k^d/(2\pi)^d$ is the $d$-dimensional momentum space integral and $f_{nm}=f_n-f_m$ is a difference of occupation functions $f_n$.
One can indeed verify directly that Eq.~\eqref{eq:kubo} is not gauge invariant under $U(1)$ gauge transformations of the Bloch wave function. 
To overcome this problem, a k-splitting procedure was suggested~\cite{2008PhRvBZhang}, for example via multiplication with $e^{i \kappa \hat r_\mu}$, performing $\partial_\kappa$ and taking the limit $\kappa\to0$ at the end, which typically leads to very convoluted expressions~\cite{shitade2022spin, liu2023topological, 2024arXivMa}. As was pointed out recently~\cite{shitade2022spin}, k-splitting constitutes a non-standard order of limits that can introduce additional spin polarization terms which are not related to any spin current. Another direction~ \cite{Monaco2020,2024NatCoLin} is to consider a mixed-representation calculation, which makes the gauge invariance of the final result difficult to verify.
Our main point in this letter is that Eq.~\eqref{sc_curr} cannot be employed to derive the SHC, at least not in the way it was done previously. 

\paragraph{Spin polarization and spin shift vector.---}
As Eq.~\eqref{eq:kubo} cannot yield the SHC unless it is regulated or otherwise modified, we re-examine the original definition of the spin current.
To this end, we turn to the modern theory of charge polarization~\cite{PhysRevB.47.1651, PhysRevB.48.4442, RevModPhys.66.899, Resta2010}. The effective charge polarization can be defined in terms of the Berry connection 
$\mathcal{A}_{\mu,nm}(k)=i\langle n | \partial_{k_\mu} m\rangle$~\cite{2010RvMPXiao} 
as the integral over the difference $\mathcal{P}_{\mu,nn}=\mathcal{A}_{\mu,nn}-\mathcal{A}^0 _{\mu,nn}$, where $\mathcal{A}^0$ is a reference phase defined with respect to the high-symmetry points in the crystal. 
The effective polarization vector $\mathcal{P}_\mu$ is gauge invariant, but still depends on the choice of the unit cell origin, i.~e.\ it changes when uniformly shifting $\mathcal{A}^0_\mu$, without changing the orbital embedding. 
In order to calculate the anomalous Hall current, we require the off-diagonal matrix elements of the intracell position $\mathcal{P}_\mu$, given by
$\mathcal{P}_{\mu,nm}
    =\mathcal{A}_{\mu,nm}-\mathcal{A}^0 _{\mu,nm}\delta_{nm}
    =\langle n |\hat{e}_{\mu,nm}|m\rangle+
     \Delta_{\mu,nn}\delta_{nm}$,
where the operator $\hat e_{\mu,nm}=P_ni\partial_\mu P_m$ 
with the band projector $P_n=|n \rangle\langle n|$  is known as the Wilczek-Zee connection~\cite{Vishwanath.Ahn.2022,2025PhRvBMitscherling} and gives rise to the Berry curvature and thus the anomalous velocity
$\Omega_{\mu\nu,nn}=
\sum_{m\neq n}i\operatorname{tr}[\hat e_{\mu,nm}\hat e_{\nu,mn}-\hat e_{\nu,nm}\hat e_{\mu,mn}]=
i\operatorname{tr}[P_n\partial_\mu P_n\partial_\nu P_n-P_n\partial_\nu P_n\partial_\mu P_n]$. We note that $\mathrm{tr}[P_ni\partial_\mu P_n]=\mathcal{A}_{\mu,nn}-\mathcal{A}^{\mathrm{diag}}_{\mu,nn}=0$, i.~e. $\mathcal{A}^{\mathrm{diag}}_{\mu,nn}$ subtracts the diagonal elements of the connection. In contrast, $\Delta_{\mu,nn}=\mathcal{A}^{\mathrm{diag}}_{\mu,nn}-\mathcal{A}^0_{\mu,nn}$  is purely diagonal in band indices and does not contribute to the Hall current.

Following the same construction principle, we employ the effective spin polarization as first derived in Ref.~\cite{chen2019spinhalleffects}, $\bm{\mathcal{P}}^\alpha = \tfrac{1}{2}\langle \{\hat{s}^\alpha, \hat{r}-\mathcal{A}^0\}\rangle $ and partition it into two gauge invariant parts, 
\begin{align} \label{eq: quantum_geometric_tensor}
    \mathcal{P}^\alpha_{\mu,nn}
    &=\tfrac{1}{2}\operatorname{tr}[P_n [\hat s^\alpha, i\partial_\mu P_n]]+
     \Delta^{\alpha}_{\mu,n}.
\end{align}
The first part of Eq.~\eqref{eq: quantum_geometric_tensor} is independent of the unit cell origin, whereas $\Delta^{\alpha}_{\mu,n}=s^\alpha_{nn}(\mathcal{A}^{\mathrm{diag}}_{\mu,nn}-\mathcal{A}^0 _{\mu,nn})=s^\alpha_{nn}\Delta_{\mu,n}$ measures by how much the spin position is off-center from the unit cell. 
Here, $s^\alpha_{nm}=\langle n| \hat{s}^\alpha|m\rangle$ are matrix elements of the spin operator. 
While it is generally $\mathrm{tr}[P_ni\partial_\mu P_n]=0$ for the charge polarization, a similar statement does not hold for the spin polarization. For an isolated band we can define a spin shift vector,
\begin{align}
\mathcal{S}^\alpha_{\mu,n}
    &=\tfrac{1}{2}\operatorname{tr}[P_n[\hat s, i\partial_\mu P_n]]
=\tfrac{1}{2}\langle n|\{\hat{s}^\alpha, \hat{r}_\mu\}| n\rangle-s^{\alpha}_{nn}\mathcal{A}_{\mu,nn}.
\label{eq:shift_new}
\end{align}
This gauge-invariant expression is generically nonzero and has units of a distance times spin. It thus constitutes a shift vector which measures the proper distance between spin-up and spin-down centers of the Bloch wave function (cf.\ Suppl.\ Material~\footnote{See supplementary information for more details about the derivation of the conserved conductivity via Kubo formula and the spin polarization~\cite{McKay2024,2017PhRvBFregoso}, spin Chern number~\cite{2005JPSJFukui}), the Kane-Mele Rashba model and DFT details~\cite{1996PhRvBKresse,1999PhRvBKresse,1996PhRvLPerdew,1997PhRvBMarzari}. We furthermore list the various proposed spin Hall conductivities and compare them~\cite{2019PhRvBRyoo}.}). Shift vectors have recently emerged as a versatile tool in analyzing global properties of the band structure~\cite{2022PhRvBBruno,2024PhRvBZhu,Paiva2024,Avdoshkin2024,Chen2025}, because they measure the real space displacement between two different wavefunctions.

In complete analogy to $\mathcal{P}$, one can evaluate the time dependence
of
$\tfrac{d}{dt}\mathcal{P}^\alpha_{\mu}(t)=\tfrac{d}{dt}(\mathcal{S}_{\mu}(t)+\Delta^\alpha_{\mu}(t))$, which can be shown to be identical to the current operator as defined from the continuity equation~\cite{Note1}.
Our main messsage is the simple statement that a spin dipole defined via $\bar{\mathcal{P}}^\alpha_\mu=\{\hat{s}^\alpha, \hat{r}_\mu\}$ [Eq.~\eqref{sc_curr}] will depend on the global position within the crystal, and is thus unable to capture the spin Hall conductivity of the bulk; while $\mathcal{P}^{\alpha}_{\mu}$ [Eq.~\eqref{eq: quantum_geometric_tensor}] is gauge invariant and only depends on the choice of the unit cell origin.  

\paragraph{Spin Hall conductivity formula.---}
We first present the conductivity associated with $\tfrac{d}{dt}\mathcal{S}_{\mu}(t)$ and  address the second part $\tfrac{d}{dt}\Delta_{\mu}^\alpha(t)$ separately.
Using the spin shift vector definition according to Eq.~\eqref{eq:shift_new} in terms of matrix elements, one immediately recovers the gauge invariant part of Eq.~\eqref{eq:kubo}, with the intraband positions projected out.
On the other hand, in a quantum geometric approach we identify the off-diagonal elements of $\mathcal{S}^\alpha_\mu$ as the spin-weighted Wilczek-Zee connection $\hat e^\alpha_{\mu,nm}=\tfrac{1}{2}P_n(i\partial_\mu P_n\hat s-\hat s  i\partial_\mu P_m)P_m$, for $m\neq n$. The transverse response related to the SHC then takes the form $\operatorname{tr}[\hat e^\alpha_{\mu,nm}\hat e_{\nu,mn}-\hat e_{\nu,nm}\hat e^\alpha_{\mu,mn}]$, leading to a compact expression of the conserved spin conductivity, \allowdisplaybreaks[4]
\begin{subequations}
\label{eq:main_torsion}
\label{eq:main_result} 
\begin{align}
    \sigma^\alpha_{\mu\nu} &= - \frac{e}{2\hbar}
    \int_{\bm{k}} \sum_{n,m\neq n}\!\! f_{nm}\operatorname{Im} [\operatorname{tr}[P_n(\hat s^\alpha \partial_\mu P_m
    \notag\\ & \qquad\qquad   -\partial_\mu P_n\hat s^\alpha)P_m\partial_\nu P_n] ]\label{eq:main_a}\\
&= \frac{e}{2\hbar}
    \int_{\bm{k}} \sum_{n,m\neq n}\!\! f_{nm}\operatorname{Im}\Bigl[\sum_{l\neq m}s^\alpha_{nl}\mathcal{A}_{\mu,lm}\mathcal{A}_{\nu,mn}
    \notag\\ & \qquad\qquad +\sum_{l\neq n}\mathcal{A}_{\mu,nl}s^\alpha_{lm}\mathcal{A}_{\nu,mn}\Bigr],
\end{align}
\end{subequations}
where for $n\neq l$ the Berry connection can be expressed in terms of the velocity matrix elements as $\mathcal{A}_{\mu,nl}=i\hbar v_{\mu,nl}/({\varepsilon_l -\varepsilon_n})$ with $\varepsilon_l$ and $\varepsilon_n$ denoting the eigenenergies of the states $|l\rangle$ and $|n\rangle$, respectively. Eq.~\eqref{eq:main_torsion} is our first main result, which is manifestly gauge invariant. 
We note that in the non-Abelian case with $N$-fold degeneracy in band $n$, the one-dimensional projector $P_n$ should be replaced by the corresponding subspace projection. Then Eq.~\eqref{eq:main_a} naturally implies $\otimes_n U\left(N_n\right)$ invariance under
unitary transformations~\cite{2025PhRvBMitscherling}. In practice, treating Eq.~\eqref{eq:main_result} as non-degenerate remains a useful approximation for systems with isolated band crossings, as the contribution of each isolated degeneracy point to the Brillouin-zone integral has measure zero. However, exact degeneracies require a fully non-Abelian treatment.

The second term containing $\Delta_{\mu}$ gives rise to a contribution to the SHC which depends on the surface termination. It reads $\bar\sigma^\alpha_{\mu\nu} =\frac{e}{2\hbar}\int_{\bm{k}}\bigl[ \sum_{n,m\neq n}\! f_{nm}(\Delta_{\mu,n}+\Delta_{\mu,m})\operatorname{Im}[s^\alpha_{nm}\mathcal{A}_{\nu,mn}] \bigr]$. However, as the boundary generically breaks translation symmetry and has been found to create many additional contributions to the spin polarization and spin accumulation~\cite{shitade2022spin,2010PhRvBsonin}, we refrain from analyzing $\bar\sigma^\alpha_{\mu\nu}$ isolated from these latter effects. Inside the bulk, $\bar\sigma^\alpha_{\mu\nu}$ remains unmeasurable as it can be absorbed in the definition of the boundary term of the spin torque density~\cite{shi2006proper}.

\paragraph{Comparison of Spin Hall conductivity formalisms.---}
An important corollary of the improved definition of the spin polarization regards the differences in the SHC between two-subspace systems and the general multiband case.
To this end, let us employ the projectors on the occupied states $P(\mathbf{k})=\sum_{n \in \mathrm{occ}} |n(\mathbf{k})\rangle\langle n(\mathbf{k})|$ and unoccupied states $Q =1 -P$. Assuming that each subspace is degenerate at every k-point, Eq.~\eqref{eq:main_torsion} reduces to the canonical operator for the non-Abelian Berry curvature  $\mathcal{\hat F}_{\mu \nu}= i[(\partial_\mu P), (\partial_{\nu}P)]$, weighted by the spin projection,
\begin{align} \label{eq:occ-unocc-projector}
    &\sigma^\alpha_{\mu\nu} = \frac{e }{\hbar}\!\int_{\bm{k}}\!\!  \operatorname{Im}\mathrm{tr}
    \bigl[(P \hat{s}^\alpha P - Q \hat{s}^\alpha Q)(\partial_\mu P)(\partial_\nu P) \bigr]. 
\end{align}
While this simplification is obviously true for Hamiltonians with exactly two eigenenergies, one can show that it also holds for general multiband Hamiltonians as long as they carry  certain symmetries. Namely, this encompasses systems with particle-hole symmetry or chiral symmetry, as well as some combined symmetries or systems where $[P,s]=0$~\cite{Note1}. 

For an insulator, Eq.~\eqref{eq:occ-unocc-projector} can be further simplified. To this end, we utilize that by construction, a shift vector describes a global section, meaning that for an isolated subspace $P=1-Q$, the Brillouin zone integral of its rotation is identically zero~\cite{Paiva2024}. 
This condition, $\int \nabla \times \operatorname{tr}[P[\hat s, i\partial_\mu P]]=0$, can be equivalently stated as
$\int_{\mathbf{k}} \operatorname{tr}[P\hat{s}^\alpha P\mathcal{F}_{\mu\nu}] = -\int_{\mathbf{k}} \operatorname{tr}[Q\hat{s}^\alpha Q\mathcal{F}_{\mu\nu}]
$.
Together with Eq.~\eqref{eq:occ-unocc-projector} we thus attain,
\begin{align}
\label{eq:kubo2}
    \sigma^\alpha_{\mu\nu} =-\frac{e}{\hbar}
    \int_{\bm{k}} \sum_{n,m\in \mathrm{occ}}\!\!\!\! s^\alpha_{nm} \mathcal{F}_{\mu\nu, mn}.
\end{align}
This equation together with Eq.\eqref{eq:occ-unocc-projector} is our second main result, they are manifestly antisymmetric in both spatial indices and band indices.
Eq.~\eqref{eq:kubo2} was recently reported in Ref.~\cite{2024PhRvRPan} based on a semiclassical approach.
However, we reiterate that \eqref{eq:kubo2} only holds for certain insulators, even though it is more computationally accessible than Eq.~\eqref{eq:main_torsion}. 

\begin{figure}[tbp]
\includegraphics[width=0.9\linewidth]{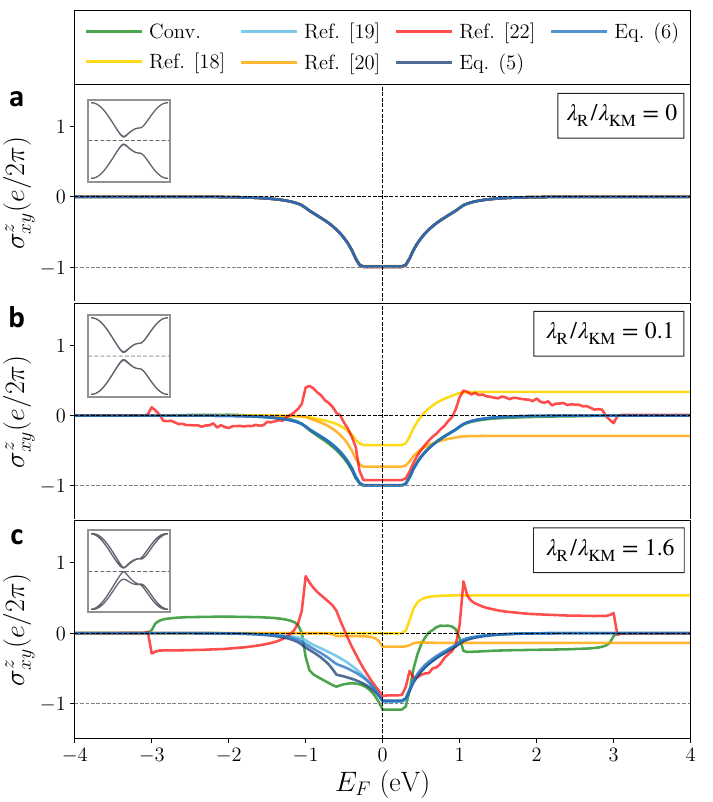}
\caption{ \label{fig:fig1} Calculated spin Hall conductivity ($\sigma^z_{xy}$)  on the Kane-Mele model with different spin Hall formalisms at different Fermi energy ($E_F$) as varying the Rashba force parameter $\lambda_R$ for (a) the quantum spin Hall regime without Rashba coupling, $\lambda_{\mathrm{R}}/\lambda_{\mathrm{KM}}=0$, (b) weak Rashba regime, $\lambda_{\mathrm{R}}/\lambda_{\mathrm{KM}}=0.1$, and (c) strong Rashba regime, $\lambda_{\mathrm{R}}/\lambda_{\mathrm{KM}}=1.6$. The calculations are performed for a honeycomb lattice, whose band structure along the $\Gamma-K-M-\Gamma$ k-path is shown in the upper-left corners of the plots. Computational details are provided in the Suppl.\ Material~\cite{Note1}.
}
\end{figure}

It is worthwhile to compare this non-Abelian response to the Abelian case where the occupied state encompasses a single band with index $n$. 
It was previously proposed the SHC is constituted by a spin-weighted Berry curvature~\cite{xiao2021conserved},
\begin{equation}
\label{eq:bandresolved}
    (\tilde\sigma^\alpha_{\mu\nu})_n = -\frac{e}{\hbar}\int_{\bm{k}}\!\!   s_{nn}^\alpha \mathcal{F}_{\mu \nu, nn},
\end{equation}
Since the total Berry curvature of any finite-dimensional Hilbert space vanishes~\cite{2005NuPhBShindou}, for the band structure without spin mixture: $\forall n$ $[P_n,s^\alpha]=0$, this can also be transformed into $
     s_{nn}^\alpha \mathcal{F}_{\mu \nu, nn} = -\sum_{m\neq n} s_{mm}^\alpha \mathcal{F}_{\mu \nu, mm}
     =-\sum_{m \neq n} s_{mm}^\alpha \varepsilon_{\mu \nu}i\langle \partial_\mu n |m\rangle \langle m | \partial_\nu n\rangle
$, which recovers another expression recently proposed in the literature~\cite{liu2023topological, 2024arXivMa}. However, the latter formulations cannot be applied to generic multi-band systems. 
For example, even though Eq.~\eqref{eq:kubo2} looks deceptively similar to the single-band expression in Eq.~\eqref{eq:bandresolved} after setting $P=P_n=|n\rangle\langle n|$, the band-resolved contributions to the conductivity are not additive, i.~e. $\sigma^\alpha_{\mu\nu}\neq \sum_{n \in \mathrm{occ}}(\tilde\sigma^\alpha_{\mu\nu})_n$ (cf. Fig.~\ref{fig:fig1}), even if the bands are degenerate only in isolated crossing points. 
Crucially, in the presence of SOC and time-reversal symmetry, the minimal number of (partially) occupied bands is 2, meaning that the general case Eq.~\eqref{eq:main_result} is relevant for a large class of materials considered in spin transport applications~\cite{2021JPCMroadmap}. 

As it is expected for dissipationless Hall response, $\sigma^\alpha_{\mu\nu}$ as defined by Eq.~\eqref{eq:main_result} only depends on the wavefunction and is manifestly gauge invariant. An analysis of the magnetic point groups furthermore shows that Eq.~\eqref{eq:main_result} has the same symmetry-allowed components as time-reversal-even conventional SHC~\cite{2015PhRvBSeemann}. 
In the following, we will investigate the properties of Eq.~\eqref{eq:main_result} for a few representative examples.
For a coherent discussion, we point out that
(i) the spin Hall effect has to vanish identically in the vacuum, and thus also for empty and fully occupied band structures.
(ii) As long as the gap remains finite, the SHC changes adiabatically upon weakly perturbing the band-projected direction of the spin. In particular, the quantum spin Hall effect cannot be annihilated by infinitesimal breaking of spin conservation. 
(iii) In the topological insulator in two dimensions, the spin Hall response is created by boundary currents, in accordance with the well-known bulk-boundary correspondence~\cite{Chiu2016,2009PhRvBProdan,2024NatCoLin, sousa2025topological}. Thus, the intrinsic spin Hall conductivity cannot exceed the quantum conductance of all protected boundary channels combined [cf. End Matter].

\paragraph{Honeycomb lattice model.---} A paradigmatic toy model for a spin-Hall effect is the Kane-Mele model on a Honeycomb lattice~\cite{Note1, 2005PhRvLKaneMele,2006PhRvLMurakami,2024arXivTamaya}.
This model hosts a quantum spin Hall insulator driven by Kane–Mele SOC ($\lambda_{\mathrm{KM}}$) while Rashba SOC ($\lambda_{\mathrm{R}}$) breaks spin conservation.
Figure~\ref{fig:fig1} compares several prescriptions for $\sigma^z_{xy}$, i.~e{.} the out-of-plane component $\hat z$ of the SHC.
Specifically, we compare the conventional formula and our result to the Abelian SHC~\cite{liu2023topological, xiao2021conserved,shitade2022spin}, and the non-Abelian sum over occupied states~\cite{2024PhRvRPan}. 

In the absence of Rashba SOC, spin is conserved, and the half-filled system exhibits a well-defined quantized SHC of magnitude $e/2\pi$~\cite{2005PhRvLKaneMelegraphene}. 
All approaches agree in this regime and yield the same energy-resolved SHC curve as shown in Fig.~\ref{fig:fig1}a. Turning on $\lambda_R$ changes the spin polarization of the bands $\langle s^z\rangle$ and produces a spin torque, which should affect the $\sigma^z$ as well. Figure~\ref{fig:fig1}b showcases the resulting drastic differences at small Rashba SOC ($\lambda_R/\lambda_{\text{KM}}\ll1$). Both the conventional SHC and the spin torque formalism~\cite{shitade2022spin} yield dramatically different curves in the metallic regime. In the Suppl.\ Info.~\cite{Note1} we show that the point splitting for the position operators employed in Ref.~\cite{shitade2022spin} does pick up the same terms as in Eq.~\eqref{eq:main_result}, but in addition acquires non-diffusive terms due to the finite-momentum nature of the response. The Abelian SHCs from Ref.~\cite{liu2023topological, xiao2021conserved} show strong but dissimilar reduction in the topological gap area, combined with a nonzero SHC for chemical potentials exceeding the bandwidth (cf. criteria i,ii). We note that the latter issues and the fact that the Abelian formulas yield differing results are unrelated to band crossings in the hexagonal model but merely a result of occupying more than one band.

For larger Rashba SOC ($\lambda_R/\lambda_{\text{KM}}>1$,  Fig.~\ref{fig:fig1}c), we find that the conventional SHC exhibits an unphysical enhancement in the gap beyond the bound dictated by the spin Chern number $C_S$, violating criterion (iii). In contrast, Eq.~\eqref{eq:main_result} and similar to ours Ref.~\cite{2024PhRvRPan} shows only a small reduction compared to the quantised SHE in Fig.~\ref{fig:fig1}a and retains the overall shape of the SHC. This can be understood as adding the effective Rashba field to the counterpropagating spin up and spin down edge channels in the topological insulator. As spin is not conserved for $\lambda_R\neq0$, the edge modes can now exchange some spin polarization, leading to a smooth but non-catastrophic decrease in conductivity with increasing $\lambda_R$. 
Additional comparisons of the SHCs values inside the topological gap can be found in the Suppl.~Info.~\cite{Note1}. 

\begin{figure}[tbp]
\includegraphics[width=\linewidth]{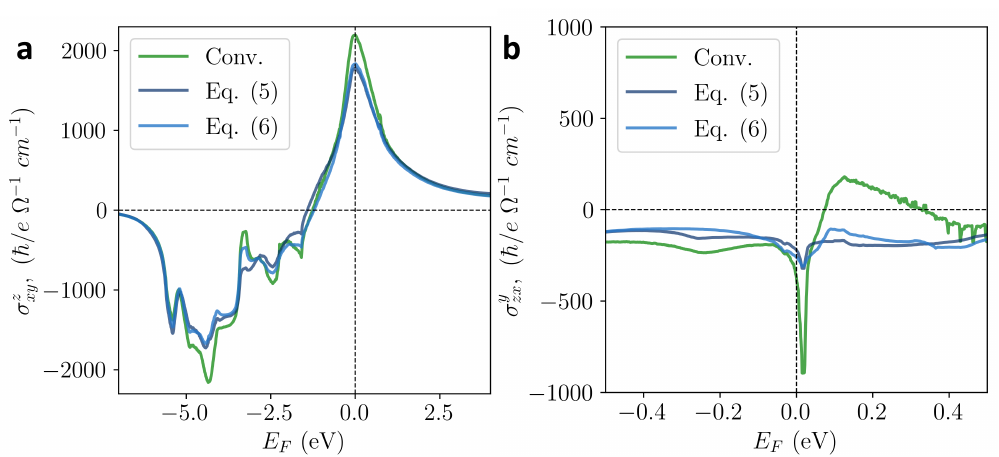}
\caption{ \label{fig:fig2}  Comparison between the conventional and new definition of the spin Hall conductivity in (a) Pt and (b) TaAs. For TaAs, the representative tensor component $\sigma^y_{zx}$ is shown. }
\end{figure}

\paragraph{Realistic materials.---} 
Compared to the conventional SHC, our formalism [Eq.~\eqref{eq:main_result}] shows a much smoother dependence on the chemical potential in model systems as well as realistic materials. This is due to the numerical stability by construction.
To demonstrate the usability of Eq.~\eqref{eq:main_result}, we proceed with the calculation of the bulk SHC for two material examples (Fig.~\ref{fig:fig2}). We present a comparison between the conventional SHC, Eq.~\eqref{eq:occ-unocc-projector} and Eq.~\eqref{eq:main_result} in Pt and TaAs, which are two interesting materials for spintronics with a high spin current response near the Fermi energy~\cite{2008PhRvLGuo, 2016PhRvLSun}. As seen in Fig.~\ref{fig:fig2}a, in Pt the conserved SHC differs only quantitatively from the conventional one, which is to be expected because the SOC is mostly Ising-like.
In contrast, the SOC in Weyl semimetal TaAs is of the Rashba and Weyl type. In the latter, the deviation is substantial, even resulting in the opposite sign of the SHE between conventional and conserved conductivities. In these material examples containing many bands, the difference between Eq.~\eqref{eq:occ-unocc-projector} and Eq.~\eqref{eq:main_result} is small but not zero, confirming the inequivalent physical content of both expressions.

\paragraph{Conclusions.---}

We have derived an explicit expression for the intrinsic SHC in terms of a spin-weighted Wilczek-Zee connection [Eq.~\eqref{eq:main_result}], and discussed its close relationship to the spin shift vector and the effective spin polarization. We further illuminated the quantum geometric origin by reducing the SHC to the non-Abelian spin-weight of the Berry curvature, a simplification that holds for certain insulators [Eq.~\eqref{eq:kubo2}].
Our results capture the intrinsic spin Hall effect in the bulk for metals and insulators.
We note that additional contributions to the SHC from extrinsic scattering at dilute impurities~\cite{xiao2021conserved} are unrelated to the physics discussed in this letter. 

Our results highlight that replacements of the kind $\tfrac{1}{2}\{\hat s,\hat r\} \to \hat{s}\hat{r} $ which are frequently used in semiclassics, are ill-suited for treating complex quantum materials and should be avoided. 
We showcased the power of analyzing linear response quantities by means of  quantum geometric projector calculus, revealing the underlying mechanism of intrinsic spin Hall currents.

\begin{acknowledgments}
\emph{Acknowledgments ---} We thank Carolina Paiva, Roni Ilan and Johannes Mitscherling for many insightful discussions. {B.Y.} acknowledges support by the Israel Science Foundation (ISF: 2974/23).
{T.H.} acknowledges financial support by the European Research Council (ERC) under grant QuantumCUSP (Grant Agreement No. 101077020). 
\end{acknowledgments}

\emph{Data availability---}The data that support the findings of
this article are available upon reasonable request from the
authors.

\emph{Conflicts of interest---}Authors declare no conflict of
interest.

\bibliographystyle{apsrev4-2}
\bibliography{main}

\section{End Matter}
\paragraph{Non-quantized Quantum Spin Hall response ---}
We formulate the bound in a lead without SOC, where the spin component along a fixed axis $\alpha$ is conserved. There the torque $\hat\tau^\alpha=(i\hbar)^{-1}[\hat s^\alpha,H]$ vanishes, so the proper (conserved) spin current $\hat{\bm J}^s=d(\hat s^\alpha\hat{\bm r})/dt=\tfrac12\{\hat s^\alpha,\hat{\bm v}\}+\hat{\bm r}\,\hat\tau^\alpha$ coincides with the conventional one, $\tfrac12\{\hat s^\alpha,\hat{\bm v}\}$. Moreover, since $\hat s^\alpha$ commutes with the velocity, the spin flux through a cross-section of the lead is simply obtained by counting the carriers of either spin projection that pass through it, independently of where the cross-section is placed.

Consider carriers that all pass through such a cross-section in the same direction, and let $I_\uparrow$ and $I_\downarrow$ be the numbers per unit time with spin projection $+\hbar/2$ and $-\hbar/2$ along $\alpha$. The particle flux is $I=I_\uparrow+I_\downarrow$, and the spin flux is
\begin{equation}
I^s=\frac{\hbar}{2}\,(I_\uparrow-I_\downarrow)=\frac{\hbar}{2}\,P\,I,
\qquad P=\frac{I_\uparrow-I_\downarrow}{I_\uparrow+I_\downarrow},
\end{equation}
i.e.\ the particle flux times the spin polarization of the carriers. Because all carriers move in the same direction, both rates are non-negative, $|P|\le1$, and
\begin{equation}\label{eq:principle}
|I^s|\le\frac{\hbar}{2}\,I ,
\end{equation}
with equality only if all carriers are fully polarized along $+\alpha$ or $-\alpha$. This latter case implies that counter-propagating carriers of opposite spin carry spin without any net particle flux, which is how a pure spin current can arise without charge transport.

In a transport measurement, the applied bias adds carriers which flow in a single direction. For one perfectly transmitted channel, a bias $V>0$ adds the particle flux $I=|e|V/2\pi\hbar$, such that  Eq.~\eqref{eq:principle} yields for the spin conductance $G^s=\lim_{V\to0^+}I^s/V$
\begin{equation}
|G^s|\le\frac{\hbar}{2}\,\frac{|e|}{2\pi\hbar}=\frac{|e|}{4\pi}.
\end{equation}

In the presence of SOC, the spin torque is nonzero and the conventional and conserved spin currents not only differ, without imposing boundary conditions neither is bounded by Eq.~\eqref{eq:principle} at a given cross-section. 
The bound nevertheless constrains the proper current, i.~e.\ the diffusivity. Namely, for a vanishing average torque density the latter obeys a continuity equation such that in the steady state its total flux exiting the sample equals the spin flux entering from the leads, which is bounded by $|e|V/4\pi$ per perfectly transmitted channel. 

\pagebreak
\onecolumngrid
\newpage
\appendix

\setcounter{equation}{0}
\renewcommand{\theequation}{S.\arabic{equation}}

\begin{center}
{\large\bfseries\strut
Supplemental Information for ``The non-Abelian Quantum geometry\\\strut of the Intrinsic Spin Hall Effect''}\\[.5\baselineskip]
Diana Golovanova$^{1}$, Binghai Yan$^{1,2}$, Tobias Holder$^{3}$\\[.5\baselineskip]
$^1$Department of Condensed Matter Physics, Weizmann Institute of Science, Rehovot 7610001, Israel\\
$^2$Department of Physics, The Pennsylvania State University, University Park, Pennsylvania 16802, USA\\
$^3$School of Physics and Astronomy, Tel Aviv University, Tel Aviv, Israel
\end{center}

This supplemental information reviews the Kubo formula for the spin Hall conductivity (Sec. A), explains the definition and properties of spin-projected Berry connections and the spin shift vector for both Abelian and non-Abelian cases (Sec. B), and gives additional details for the derivation of the conserved spin current (Sec. C). We also provide a full list of all SHCs which are compared in the main text (Sec. D), comment on the Spin Chern number calculation (Sec. E), and present the toy model spin-orbit-coupling Hamiltonian (Sec. F). Finally, we provide the details of DFT calculations (Sec. G).

\section{Appendix A. Kubo definition of conserved conductivity.}
We begin with the linear-response Kubo formula for the spin conductivity tensor $\sigma_{\mu\nu}^\alpha(\omega)$. At zero temperature, the linear response $\delta \langle  J (\omega)\rangle =\Pi_{\mu \nu}^\alpha(\omega) A(\omega)$ is given by the time integral of the current-current correlation function:
\begin{align}\label{eq:kubo_time_domain}
\Pi_{\mu \nu}^\alpha(\omega) = \frac{i e}{\hbar} \int_{0}^{\infty} dt \, e^{i(\omega + i\eta)t} 
\int_{\mathrm{BZ}}\!\!
\langle [\hat{J}_{\mu}^\alpha(t), \hat{v}_{\nu}(0)] \rangle,
\end{align}
where $\hat{J}_{\mu}^\alpha(t)=\frac{d}{dt} \frac{1}{2}\{ \hat{s}^\alpha(t), \hat{r}(t)\}$ is a conserved current, $\hat{v}_\nu$ denotes the electric current corresponding to electron moving under the electric potential $V(\omega) = e \sum E_\nu(\omega) r_\nu = i\omega e \sum A_\nu(\omega) r_\nu$, with electric charge $e$. $\eta \to 0^+$ is a small parameter that ensures the integral converges (representing an adiabatic turning-on of the electric field), and $\langle ... \rangle$ denotes the equilibrium expectation value. The d-dimensional momentum integral is $\int_{\mathrm{BZ}}=\int \mathrm{d} k^d/(2\pi)^d$. From the linear response, we can get the conductivity as well $\sigma_{\mu\nu}^\alpha(\omega)=\frac{\Pi_{\mu \nu}^\alpha(\omega)-\Pi_{\mu \nu}^\alpha(0)}{i\left(\omega+i 0^{+}\right)}$.

To evaluate the commutator $\langle [\frac{d}{dt}\{\hat{s}^\alpha(t), \hat{r}_\mu(t)\}, \hat{v}_\nu(0)]  \rangle$, we perform the trace in the basis of the unperturbed single-particle Hamiltonian. For a crystal, these are the Bloch states $|n(\mathbf{k})\rangle$ with eigenvalues $\epsilon_{n\mathbf{k}}$. To keep the notation clean, we will suppress the momentum argument where possible. The expectation value is taken over the Fermi sea of occupied states with the Fermi-Dirac distribution $f_n$,
\begin{align}
    \langle [\frac{d}{dt}\{\hat{s}^\alpha(t), \hat{r}_\mu(t)\}, \hat{v}_\nu(0)] \rangle &= \sum_{n} f_n \langle n | (\frac{d}{dt}\{\hat{s}^\alpha(t), \hat{r}_\mu(t)\} \hat{v}_\nu(0) - \hat{v}_\nu(0) \frac{d}{dt}\{s^\alpha(t), \hat{r}_\mu(t)\}) | n \rangle  \notag\\
    &= \sum_{n,m} f_n \left( \langle n | \frac{d}{dt}\{s^\alpha(t), \hat{r}_\mu(t)\} | m \rangle \langle m | \hat{v}_\nu(0) | n \rangle - \langle n | \hat{v}_\nu(0) | m \rangle \langle m | \frac{d}{dt}\{s^\alpha(t), \hat{r}_\mu(t)\}| n \rangle \right)  \notag\\
    &= \sum_{n,m} (f_n-f_m) \left( \langle n | \frac{d}{dt}\{s^\alpha(t), \hat{r}_\mu(t)\} | m \rangle \langle m | \hat{v}_\nu(0) | n \rangle \right),
\end{align}
where a complete set of states $\sum_{m} |m\rangle\langle m| = 1$ was inserted between the two velocity operators. Next, we evaluate the time dependence of the Heisenberg operators,
\begin{align}
\langle n | O(t) | m \rangle 
&= \langle n | e^{iHt/\hbar} O(0) e^{-iHt/\hbar} | m \rangle = e^{i(\epsilon_n - \epsilon_m)t/\hbar} \langle n | O | m \rangle\\
\langle n | \frac{d}{dt}O(t) | m \rangle 
&= \langle n | \frac{d}{dt}(e^{iHt/\hbar}O(0) e^{-iHt/\hbar}) | m \rangle = e^{i(\epsilon_n - \epsilon_m)t/\hbar} \frac{i}{\hbar} \langle n |[ H, O] | m \rangle.
\end{align}
Substituting this back into the expanded correlation function yields,
\begin{align}
    \langle [\frac{d}{dt}\{\hat{s}^\alpha(t), \hat{r}_\mu(t)\}, \hat{v}_\nu(0)] \rangle
    &= -\frac{1}{\hbar^2} \sum_{n,m} (f_n-f_m) \langle n |[H,\{\hat{s}^\alpha, \hat{r}_\mu\} ]| m \rangle \langle m |[H, \hat{r}_\nu ]| n \rangle e^{i(\epsilon_n - \epsilon_m)t/\hbar} \\
    &= \frac{1}{\hbar^2} \sum_{n,m} (f_n-f_m)(\epsilon_n - \epsilon_m)^2 \langle n |\{\hat{s}^\alpha, \hat{r}_\mu\} | m \rangle \langle m | \hat{r}_\nu | n \rangle e^{i(\epsilon_n - \epsilon_m)t/\hbar} .
\end{align}
This renders $\Pi_{\mu\nu}^\alpha(\omega)$ in Eq.~\eqref{eq:kubo_time_domain} as, 
\begin{align}
\Pi_{\mu\nu}^\alpha(\omega) = \frac{ie}{2\hbar^3} \sum_{n,m} 
\int_{\mathrm{BZ}}\!\!
(f_n - f_m) (\epsilon_n - \epsilon_m)^2 \langle n |\{\hat{s}^\alpha, \hat{r}_\mu\} | m \rangle \langle m | \hat{r}_\nu | n \rangle \int_{0}^{\infty} dt \, e^{i(\omega + \frac{\epsilon_n - \epsilon_m}{\hbar} + i\eta)t}.
\end{align}
Here the matrix elements and the Fermi functions do not depend on time, so that they can be pulled out of the integral.
In the usual fashion, the time integral becomes a straightforward exponential integral,
\begin{align}
\int_{0}^{\infty} dt \, e^{i(\omega + \frac{\epsilon_n - \epsilon_m}{\hbar} + i\eta)t} = \frac{i}{\omega + \frac{\epsilon_n - \epsilon_m}{\hbar} + i\eta}. \end{align}
Putting everything together leads to the definition of the linear response in the frequency domain,
\begin{align}
\Pi_{\mu\nu}^\alpha(\omega) = -\frac{e}{2\hbar^2} \sum_{n, m} 
\int_{\mathrm{BZ}}\!\!
(f_n - f_m)  (\epsilon_n - \epsilon_m)^2\frac{ \langle n |\{\hat{s}^\alpha, \hat{r}_\mu\} | m \rangle \langle m | \hat{r}_\nu | n \rangle}{\hbar\omega + \epsilon_n - \epsilon_m + i\hbar\eta}.
\end{align}
Then proceeding with Taylor expansion for $\omega$ and using DC limit $\sigma_{\mu\nu}^\alpha=\frac{\Pi_{\mu \nu}^\alpha(\omega)-\Pi_{\mu \nu}^\alpha(0)}{i\left(\omega+i 0^{+}\right)} \big|_{\omega =0}$ 

\begin{align}
\sigma_{\mu\nu}^\alpha = -\frac{ie}{2\hbar} \sum_{n, m} 
\int_{\mathrm{BZ}}\!\!
(f_n - f_m)  (\epsilon_n - \epsilon_m)^2\frac{ \langle n |\{\hat{s}^\alpha, \hat{r}_\mu\} | m \rangle \langle m | \hat{r}_\nu | n \rangle}{( \epsilon_n - \epsilon_m + i\hbar\eta)^2}.
\end{align}
$\eta \to 0^+$ is a small parameter that ensures the integral converges (representing an adiabatic turning-on of the electric field),
\begin{align} \label{eq:main_position}
\sigma_{\mu\nu}^\alpha = -\frac{ie}{2\hbar}   \sum_{n, m}
\int_{\mathrm{BZ}}\!\! 
(f_n - f_m) \langle n |\{\hat{s}^\alpha,\hat{r}_\mu\} |m \rangle \langle m|  \hat{r}_\nu | n \rangle ,
\end{align}
which is Eq.~(2) of the main text. 
The improved definition of the spin polarization [Eq.~(3) of the main text] projects out the intraband contributions. 

Let us discuss in the following under which circumstances the general SHC [Eq.~(5) of the main text] reduces to the gauge-invariant expression for spin Hall conductivity stated in Eq.~(6) of the main text. The difference between Eq. (5) and Eq. (6) can be written as:
\begin{align}
    \Lambda_{\mu\nu}=\text{Eq.}(5)-\text{Eq.}(6) = \frac{e}{2\hbar}\!\int\!\!\sum_{n\in\rm occ,\,m\in\rm unocc}\!{\rm Im}\Big[\Big(\sum_{l\in\rm occ,\,l\ne n}\mathcal A_{\mu,nl}s_{lm}+\sum_{l\in\rm unocc,\,l\ne m}s_{nl}\mathcal A_{\mu,lm}\Big)\mathcal A_{\nu,mn}\Big]
\end{align}

In contrast to Eq.(6) this term contains the inter-occupied-unoccupied spin matrix transitions as well as the connection $A_{\mu, nl}$ with band indices belonging to the same subspace $P_{occ}$ or $Q_{unocc}$. Let's consider some scenarios under which this term cancels out.

\begin{figure}[h!]
\includegraphics[width=0.7\linewidth]{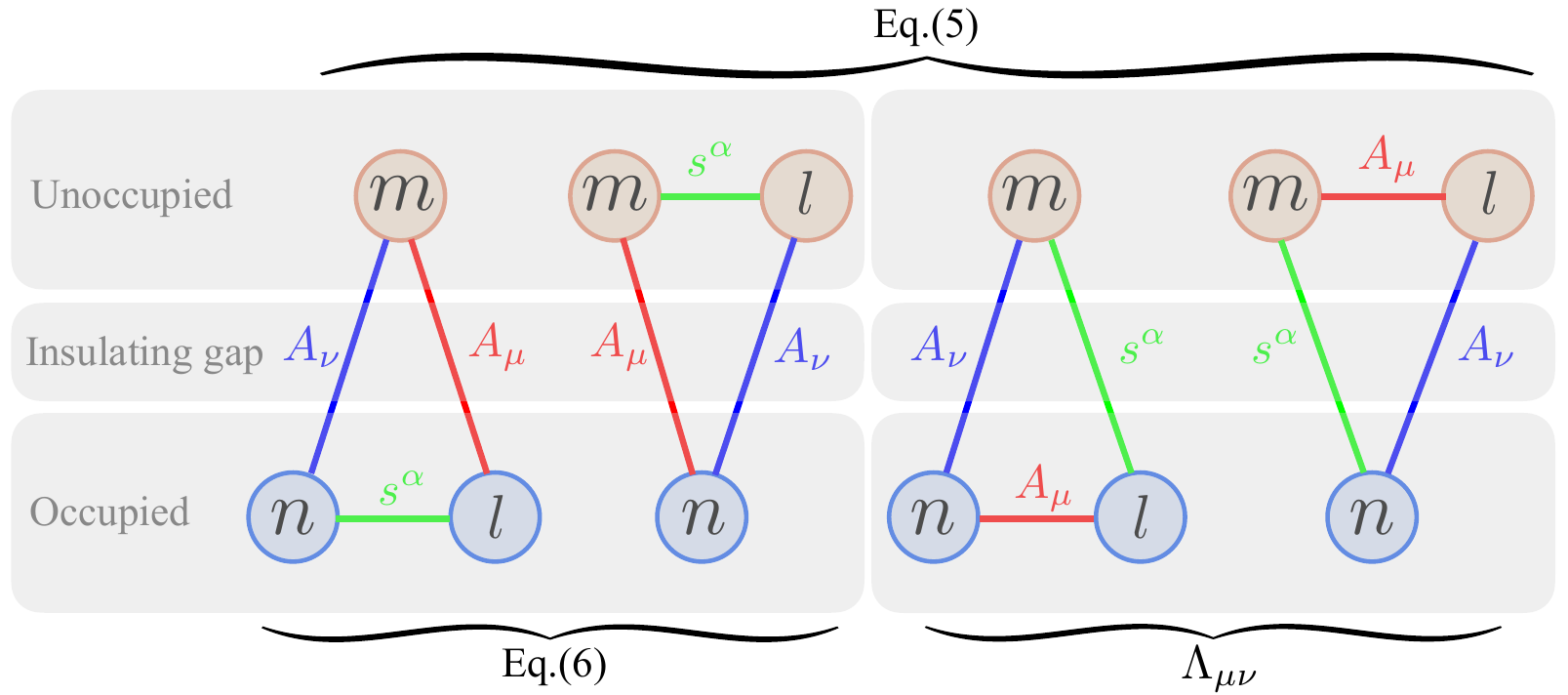}
\caption {\label{fig_appx:fig1} Diagram comparing the matrix transitions contained in Eq.~(6) and (5).}
\end{figure}

1. \textit{Particle hole symmetry.} Particle hole symmetric operator $\mathcal C_0=(\sigma^z\otimes\tau_z)K$, where $\sigma^z$ acts in spin space, $\tau_z$ in the real space and $K$ is a complex conjugation operator. If $\mathcal C_0 H(\mathbf k)\mathcal C_0^{-1}
=-H(-\mathbf k) \Rightarrow \; \text{for} \; \;
|u_{\bar n}(-\mathbf k)\rangle
=\mathcal C|u_n(\mathbf k)\rangle, \; 
\epsilon_{\bar n}(-\mathbf k)=-\epsilon_n(\mathbf k)$.
Here, $\bar n$ denotes the particle-hole partner of the $n$ state, which means that if the $n$-band belongs to the occupied subspace, then $\bar n$ is in the unoccupied subspace, and vice versa. Assuming that $\mathcal C_0$ is momentum independent, the Berry connection and spin matrix transform as
\begin{align}
    \mathcal A_{\mu,\bar n\bar m}(-\mathbf k) =\mathcal A_{\mu,nm}^{*}(\mathbf k) \\
    s_{\bar n\bar m}(-\mathbf k) =\eta_s s_{nm}^{*}(\mathbf k).
\end{align}
For convenience, introduce
\begin{align}
Z^{(1)}_{\mu\nu}(\mathbf k)
&=\sum_{\substack{n,l\in P,\;m\in Q\\l\ne n}}
\mathcal A_{\mu,nl}s_{lm}\mathcal A_{\nu,mn},\\
Z^{(2)}_{\mu\nu}(\mathbf k)
&=\sum_{\substack{n\in P,\;l,m\in Q\\l\ne m}}
s_{nl}\mathcal A_{\mu,lm}\mathcal A_{\nu,mn}.
\end{align}

The difference between Eq. (5) and (6) is then
\begin{align}
\Lambda_{\mu\nu}
=\frac{e}{2\hbar}\int_{\mathbf k}
\operatorname{Im}\left[Z^{(1)}_{\mu\nu}+Z^{(2)}_{\mu\nu}\right].
\end{align}

Under particle–hole symmetry, the first contribution transforms into
\begin{align}
Z^{(1)}_{\mu\nu}(-\mathbf k)
&=\eta_s
\sum_{\substack{n\in P,\;l,m\in Q\\l\ne m}}
\mathcal A_{\mu,ml}^{*}
s_{ln}^{*}
\mathcal A_{\nu,nm}^{*}\\
&=\eta_s
\sum_{\substack{n\in P,\;l,m\in Q\\l\ne m}}
\mathcal A_{\mu,lm}
s_{nl}
\mathcal A_{\nu,mn}\\
&=\eta_s Z^{(2)}_{\mu\nu}(\mathbf k),
\end{align}
In the same way, $
Z^{(2)}_{\mu\nu}(-\mathbf k)
=\eta_s Z^{(1)}_{\mu\nu}(\mathbf k)$.
Therefore, denoting the momentum-resolved integrand $\Lambda_{\mu\nu}$ by $\zeta_{\mu\nu}(\mathbf k)=Z^{(1)}_{\mu \nu}(\mathbf k)+ Z^{(2)}_{\mu \nu}(\mathbf k)$, we obtain
$
\zeta_{\mu\nu}(-\mathbf k) = \eta_s\zeta_{\mu\nu}(\mathbf k)$.
Integration over the entire Brillouin zone gives $\Lambda_{\mu\nu}=\eta_s\Lambda_{\mu\nu}$, so that 
for $\eta_s=-1$ we obtain $\Lambda_{\mu\nu}=0$. 

2. \textit{Chiral symmetry.} Suppose instead that the Hamiltonian satisfies
$\Gamma H(\mathbf k)\Gamma^{-1} =-H(\mathbf k)$, where $\Gamma$ is unitary and momentum independent. Assume again that $\Gamma s\Gamma^{-1}=\eta_s s$.
The important difference is the absence of complex conjugation in the transformation of the Berry connection:
\[
\mathcal A_{\mu,\bar n\bar m}(\mathbf k)
=\mathcal A_{\mu,nm}(\mathbf k).
\]
Repeating the derivation gives
\[
\begin{aligned}
Z^{(1)}_{\mu\nu}(\mathbf k)
&=\eta_s[Z^{(2)}_{\mu\nu}(\mathbf k)]^*,\\
Z^{(2)}_{\mu\nu}(\mathbf k)
&=\eta_s[Z^{(1)}_{\mu\nu}(\mathbf k)]^*.
\end{aligned}
\]
Taking the imaginary part,
this reduces to $
    \zeta_{\mu\nu}(\mathbf k) =-\eta_s\zeta_{\mu\nu}(\mathbf k)
$, from which we conclude $\Gamma s\Gamma^{-1}=s$ $\Rightarrow
\zeta_{\mu\nu}(\mathbf k)\equiv0$.

\section{Appendix B. Spin projected Berry connection and spin shift vector.}
We first discuss the case of well-separated bands.
Even though the eigenvectors of $H$ are not the eigenvectors of the Pauli matrix $\hat{s}^\alpha$ the construction of the tight-binding hamiltonian still preserves the information about spin projection (usually it is defined by SOC terms). This allows us to interpret $\langle n | \hat{s}^\alpha | n\rangle$ as spin magnetization of the wave function $|n\rangle$. So, the next splitting of the Pauli matrix also makes sense:
\begin{align}
\hat{s}^\alpha = \frac{\hbar}{2}(\mathcal{P}^+ -\mathcal{P}^-)
\end{align}
where $\pm1$ are two eigenvalues of the Pauli matrix $\hat{\sigma}^\alpha$ in its own eigenbasis and $\mathcal{P}^+$ and $\mathcal{P}^-$ are two projectors for these eigenvalues. For simple case of $\hat{s}^z$ and two band model for a spinor they are,
\begin{equation} \label{projector}
\begin{aligned}
\mathcal{P}^+ = \left(\begin{array}{cc}
1 & 0 \\
0 & 0 
\end{array}\right) , \quad
\mathcal{P}^- = \left(\begin{array}{cc}
0 & 0 \\
0 & 1 
\end{array}\right), \quad 
\hat{\sigma}^z = \mathcal{P}^+_z - \mathcal{P}^-_z
\end{aligned}
\end{equation}

Let us define two projectors $\mathcal{P}^{\alpha+}$ and $\mathcal{P}^{\alpha-}$ into the spin up and down subspaces, respectively. Clearly, it is $\mathcal{P}^{\alpha+}+\mathcal{P}^{\alpha-}=1, \; \mathcal{P}^{\alpha+}-\mathcal{P}^{\alpha-}= \hat{\sigma}^\alpha$. 

Consider the positions of spin up and spin down parts of a Bloch state, written here in an explicitly symmetrized fashion to emphasize the Hermiticity of the intraband Berry connection, which is real-valued,  
\begin{align} \label{spin_berry_connection}
\mathcal{A}^{\alpha\pm}_{n, \mu} = \langle n |\mathcal{P}^{\alpha\pm} i\overleftrightarrow{\partial_\mu} \mathcal{P}^{\alpha\pm}|n \rangle. 
\end{align}
Note that $\langle n|i\overleftrightarrow{\partial_\mu}|n\rangle=\langle n|i\partial_\mu n\rangle+\langle i\partial_\mu n| n\rangle$. 
The sum $\mathcal{A}_{ \mu,n} =\tfrac{1}{2}( \mathcal{A}^{+}_{\mu,n} + \mathcal{A}^{-}_{\mu,n})$
is then the usual Berry connection for band $n$. 
At the same time, the difference evaluates to a spin-projected Berry connection,
\begin{align}\label{eq:polarization}
\mathcal{A}^{\alpha}_{\mu,n}(\bm{k})&=
    \mathcal{A}^{\alpha+}_{\mu,n}(\bm{k}) -\mathcal{A}^{\alpha-}_{\mu,n}(\bm{k}) =\frac{1}{2}\langle n |\{ \hat{\sigma}^\alpha, i\overleftrightarrow{\partial_\mu}\}|n \rangle = \frac{1}{2}\langle n |\{ \hat{\sigma}^\alpha, \hat{r}_\mu\}|n \rangle.
\end{align}
because:
\begin{align}
    \frac{1}{2}\langle n |\{ \hat{s}^\alpha,\hat{r}_\mu\}|n \rangle 
    &= \frac{\hbar}{4}\langle n |\{ \hat{\sigma}^\alpha,\hat{r}_\mu\}|n \rangle = \frac{\hbar}{4}(\langle n | \hat{\sigma}^\alpha \hat{r}_\mu|n \rangle + \langle n |\hat{r}_\mu \hat{\sigma}^\alpha |n \rangle) 
    \\&= \frac{\hbar}{4}\left(\langle n |(\mathcal{P}^+ - \mathcal{P}^-) \hat{r}_\mu (\mathcal{P}^+ + \mathcal{P}^-) |n \rangle +\langle n |(\mathcal{P}^+ + \mathcal{P}^-) \hat{r}_\mu (\mathcal{P}^+ - \mathcal{P}^-)|n \rangle \right)  \\
    &=\frac{\hbar}{4}\left(\langle n | \mathcal{P}^+ \hat{r}_\mu \mathcal{P}^+ |n \rangle -\langle n | \mathcal{P}^- \hat{r}_\mu \mathcal{P}^+ |n \rangle +\langle n | \mathcal{P}^+ \hat{r}_\mu \mathcal{P}^- |n \rangle-\langle n |\mathcal{P}^- \hat{r}_\mu \mathcal{P}^-|n \rangle + \langle n | \mathcal{P}^+ \hat{r}_\mu \mathcal{P}^+ |n \rangle 
     \right. \notag\\&\qquad\qquad \left.
    - \langle n | \mathcal{P}^+ \hat{r}_\mu \mathcal{P}^- |n \rangle 
    + \langle n | \mathcal{P}^- \hat{r}_\mu \mathcal{P}^+ |n \rangle - \langle n | \mathcal{P}^- \hat{r}_\mu \mathcal{P}^- |n \rangle\right)
    \\&= \frac{\hbar}{2} \langle n | \mathcal{P}^+ \hat{r}_\mu \mathcal{P}^+|n \rangle - \langle n | \mathcal{P}^- \hat{r}_\mu \mathcal{P}^-|n \rangle.
\end{align}
Here, we also want to note that the spin-projected Berry connection is not a "real" connection in the differential geometry sense. To build a connection, we need to construct the orthonormal basis of states, but $\langle n | \mathcal{P}^+ \mathcal{P}^+ | m\rangle$ is not zero for $n\neq m$. This connection is closely related to the notion of spin polarization if integrated over momentum space~\cite{2005NuPhBShindou, 2017PhRvBFregoso}, and constitutes the spin position which enters the conserved current [cf.~Eq.~\eqref{sc_curr}].
However, $\mathcal{A}^{\alpha}_{\mu,n}$ itself is not gauge invariant, which means that it does not measure a proper (observable) distance between the centers of mass of both spin projections.
In contrast, we can define other gauge-invariant distances, which represent the shift of the spin-up and spin-down centers of the wavepacket from the center of the unit cell.
\begin{align}
    \Delta^+_\mu &= \frac{\langle n| \mathcal{P}^+ i\overleftrightarrow{\partial_\mu} \mathcal{P}^+ | n\rangle}{\langle n | \mathcal{P}^+| n \rangle} - \langle n|  i\overleftrightarrow{\partial_\mu} | n \rangle \\
    \Delta^-_\mu &= \frac{\langle n| \mathcal{P}^-  i\overleftrightarrow{\partial_\mu} \mathcal{P}^- | n\rangle}{\langle n | \mathcal{P}^-| n \rangle} - \langle n|  i\overleftrightarrow{\partial_\mu} | n \rangle \\
\end{align}
Through these definitions, we can also determine the gauge-invariant distance of the spin-up center of the wave packet from the spin-down center, but in the context of currents, we are also interested in the amount of charge shifted between them. Then the new gauge invariant object of spin dipole, the spin shift vector appears as
\begin{align}
    \mathcal{S}_{\mu,nn}^\alpha(\bm{k})&= \frac{\hbar}{2}(\Delta^+_\mu \mathcal{P}^+_{nn} - \Delta^-_\mu \mathcal{P}^-_{nn})= \frac{\hbar}{2}\langle n| \mathcal{P}^+  i\overleftrightarrow{\partial_\mu} \mathcal{P}^+ | n\rangle - \frac{\hbar}{2}\langle n| \mathcal{P}^-  i\overleftrightarrow{\partial_\mu} \mathcal{P}^- | n\rangle - \langle n | \hat{s}^\alpha |n\rangle \langle n |  i\overleftrightarrow{\partial_\mu} | n \rangle,
\end{align}
where the first part can be replaced by the spin-projected Berry connection and the second part is the spin-weighted Berry connection,
\begin{align}
    \mathcal{S}_{\mu, nn}^\alpha(\bm{k})&=\frac{\hbar}{2}
    \mathcal{A}^{\alpha}_{\mu,n}(\bm{k})
    -s^{\alpha}_{n}(\bm{k})\mathcal{A}_{\mu,n}(\bm{k})
    \\&=\tfrac{1}{2}\langle n |\{ \hat{s}^\alpha, i\overleftrightarrow{\partial_\mu}\}|n \rangle-s^{\alpha}_{n}\langle n | i\overleftrightarrow{\partial_\mu}|n \rangle 
    \\&= \frac{i}{2}(\langle n |\hat{s}^\alpha Q_n |\partial_\mu n \rangle - \langle \partial_\mu n | Q\hat{s}^\alpha |n \rangle)= \Im(\langle n |\hat{s}^\alpha Q_n |\partial_\mu n \rangle ).
\end{align}
The spin shift vector is gauge-invariant; it can also be verified by the direct check:
\begin{align}
\mathcal{A}_{\mu, n}^{\alpha}(\boldsymbol{k}) &\rightarrow \tilde{\mathcal{A}}_{\mu, n}^{\alpha}(\boldsymbol{k})=\mathcal{A}_{\mu, n}^{\alpha}(\boldsymbol{k}) - \langle n|\hat{\sigma}^\alpha|n\rangle \frac{\partial \theta^n(\boldsymbol{k})}{\partial k_\mu} \\
s^\alpha_n\mathcal{A}_{\mu, n}(\boldsymbol{k}) &\rightarrow \tilde{s}^\alpha_n\tilde{\mathcal{A}}_{\mu, n}(\boldsymbol{k}) =s^\alpha_n\mathcal{A}_{\mu, n}(\boldsymbol{k}) - \langle n|\hat{s}^\alpha|n\rangle \frac{\partial \theta^n(\boldsymbol{k})}{\partial k_\mu}
\end{align}

The shift vector finds the spin polarization inside the one band. Fixing the band dramatically simplifies the gauge-invariant construction of the spin shift; there is no singular connection once we remain on the same submanifold. 

The definition of the spin shift vector is closely related to Zeeman Quantum geometric tensor~\cite{2025PhRvLWang} and spin fluctuation $\delta s^\alpha := \hat{s}^\alpha - \langle s^\alpha \rangle$. Let's suppose that our Bloch state rotates with $s^\alpha$ as $|n(\lambda, \mathbf{k})\rangle = e^{-i\lambda s^\alpha}|n(\mathbf{k})\rangle$, then $|\partial_\lambda n\rangle = -i s^\alpha|n\rangle$, then we can introduce the mixed quantum geometric tensor:
\begin{align}
    g^\alpha_{\mu, n} = \langle \partial_\lambda n | Q_n | \partial_\mu n\rangle = i \langle n| s^\alpha Q_n| \partial_\mu n \rangle = i\langle n| \delta s^\alpha |\partial_\mu n\rangle
\end{align}
 where $\mathcal{S}^\alpha_{\mu, n} = \Re g^\alpha_{\mu, n}$. We then find for the real part $ \Im g^\alpha_{\mu, n} = \Im \mathcal{A}^\alpha_{\mu, n} = \frac{1}{2} \partial_\mu \langle \hat{s}^\alpha \rangle$.
We can further build the Cauchy-Schwarz bound for the spin shift vector:
\begin{align}
    &g^\alpha_{\mu, n} = \langle Qs n| Q i\partial_\mu n\rangle \\
    &|g^\alpha_{\mu, n}|^2 \le \langle n | s Q s|n\rangle \langle \partial_\mu n| Q |\partial_\mu n\rangle
\end{align}
where $\langle n | \hat{s}^\alpha Q \hat{s}^\alpha|n\rangle = \langle (\hat{s}^\alpha)^2\rangle - \langle \hat{s}^\alpha \rangle^2=(\Delta s)^2$ is the spin variance, the second part is the quantum metric $g_{\mu \mu}$. Hence,
\begin{align}
    |g^\alpha_{\mu, n}|^2 \le (\Delta s)^2 g_{\mu \mu}
\end{align}
So, the spin shift vector can be non-zero only when the state has non-zero spin fluctuations, and the Bloch wave function changes with $k_\mu$. 

All the statements for the Abelian case can be reformulated for the non-Abelian setting. Introducing the projector into the target space $P=U U^\dagger$, where $U= (|1\rangle, ... |n\rangle) $ is the matrix of occupied states, the shift vector for the non-Abelian case becomes,
\begin{align}
\label{eq:app_nonabelianshift}
   \mathcal{S}^\alpha_\mu &= \operatorname{tr}[U^\dagger \{s^\alpha, i\overleftrightarrow{\partial_\mu}\}(U)- U^\dagger s^\alpha U (U^\dagger i\overleftrightarrow{\partial_\mu}U)] = \operatorname{tr}[P[s^\alpha, i \partial_\mu P]] = \operatorname{tr}[\mathcal{A}_\mu^{\alpha}-\tilde{s}^\alpha\mathcal{A}] \\
   [\mathcal{A}_\mu^{\alpha}-\tilde{s}^\alpha\mathcal{A}]_{mn} &=
   \tfrac{1}{2}\sum_{l\notin P}\bigl(\langle m | \hat{s}^\alpha|l\rangle\langle l|i \overrightarrow{\partial_\mu}|n \rangle+
   \langle m | i\overleftarrow{\partial_\mu}|l\rangle\langle l|\hat{s}^\alpha|n \rangle\bigr),
\end{align}
where $\tilde{s}^\alpha=U^\dagger s^\alpha U$ is the spin overlap matrix, $\mathcal{A}_\mu^\alpha = U^\dagger \{s^\alpha, i \overleftrightarrow{\partial_\mu}\} U$ and $\mathcal{A} = U^\dagger \overleftrightarrow{\partial_\mu} U =2U^\dagger i \partial_\mu U$ are the spin-projected Berry connection and Berry connection of the occupied space. The second expression in Eq.~\eqref{eq:app_nonabelianshift} is guaranteed by $(\partial_\mu P) U = \partial_\mu U + U \partial_\mu( U^\dagger) U = \partial_\mu U - U  U^\dagger \partial_\mu( U ) = Q\partial_\mu (U)$. It is straightforward to check that $\mathcal{S}^\alpha_{\mu}$ is indeed gauge invariant. 

Finally, we establish the zero vorticity result for exactly two well-separated subspaces $P=UU^\dagger$ and $Q=1-P$ as stated in Eq.~(7) of the main text.
To this end, we define a shift vector $(\bm{\mathcal{S}}^\alpha)^P $ for occupied and empty states,
\begin{align}
    (\mathcal{S}^\alpha_{\mu})^P 
    = \Re \operatorname{tr} \big[ U^\dagger  s^\alpha Q i\partial_\mu (U)\big].
\end{align}
As $(\mathcal{S}^\alpha_{\mu})^P $ is gauge-invariant, it cannot contain any winding singularities when summed over a gapped subspace~\cite{2022PhRvBBruno}.
We write the curl of the shift vector over $P$
\begin{align}
   0=\int d\bm{k}(\bm{\nabla} \times (\bm{\mathcal{S}}^\alpha)^P)_z &= \varepsilon_{\mu \nu} \int d\bm{k}\partial_\mu (\Re\operatorname{tr}\big[ P is^\alpha Q \partial_\nu P \big]),
\end{align}
and decompose the expression using $\partial P = P \partial (P) Q +Q \partial (P) P$ assuming that $PQ=QP=0$, as is valid for insulators with two sets of bands which are well-separated by a gap,
\begin{align}
\label{eq:app_zerowinding}
    0=\varepsilon_{\mu \nu}\int d\bm{k} \Re \operatorname{tr}[ s \partial_\nu P i\partial_\mu P ] = \varepsilon_{\mu \nu} \int d\bm{k} \Re \operatorname{tr}[ PsP \partial_\nu (P) i\partial_\mu P + QsQ \partial_\nu P i\partial_\mu P].
\end{align}
Therefore, the occupied and empty state sums in Eq.~\eqref{eq:app_zerowinding} are opposites of each other, leading to Eq.~(7) of the main text. We caution that $\int (\bm{\nabla} \times \bm{\mathcal{S}}^P)_z\neq 0$ for a gapless (metallic) occupation, because unlike the covariant derivative or a derivative of the projector, a normal derivative creates nonzero overlaps between empty and occupied states for gapless touching points (i.~e. at a Fermi surface).

\section{Appendix C. Continuity equation and spin polarization}
We construct the continuity equation from the spin density at finite momentum, following the procedure outlined in Ref.~\cite{McKay2024}, and recover Eq.~(3) of the main text.
Define the spin density
\begin{align}
    \rho^\alpha(\bm{r})&=
    \sum_i s^\alpha_i \delta(\bm{r}-\bm{x}_i)
\end{align}
for $N$ particles with indices $i$.
The continuity equation in the Heisenberg picture is then (in this Appendix we set $\hbar=1$ and imply summation over the particle index $i$)
\begin{align}
    \partial_t\rho^\alpha(\bm{r})
    &=i[H_0,\rho^\alpha(\bm{r})]
    =-\bm{\nabla}\cdot \bm{j}^\alpha(\bm{r}).
\end{align}
After transforming to Fourier space, this becomes
\begin{align}
    \partial_t\rho^\alpha_{\bm{q}}
    &=-i\bm{q}\cdot \bm{j}^\alpha_{\bm{q}},
\end{align}
where $\rho^\alpha_{\bm{q}} =\int d\bm{r}e^{-i\bm{q}\cdot\bm{r}} \rho^\alpha(\bm{r})=\sum_i s^\alpha_ie^{-i\bm{q}\cdot\bm{x}_i}$ and $\bm{j}^\alpha_{\bm{q}} =\int d\bm{r}e^{-i\bm{q}\cdot\bm{r}} \bm{j}^\alpha(\bm{r})$.
Introducing the derivatives $\bm{v}_i=\partial_t\bm{x}_i=i[H_0,\bm{x}_i]$ and $\dot{s}^\alpha_i=\partial_t s^\alpha_i=i[H_0,s^\alpha_i]$, one can write for the rate of change in the spin density
\begin{align}
    \lim_{\delta t\rightarrow 0}\frac{\rho^\alpha_{\bm{q}}(t+\delta t)-\rho^\alpha_{\bm{q}}(t)}{\delta t}
    &=
    \partial_t \rho^\alpha_{\bm{q}}
    =
    \lim_{\delta t\rightarrow 0}
    \delta t^{-1}\Bigl(
    (s^\alpha_i+\delta t \dot{s}^\alpha_i)e^{-i\bm{q}\cdot(\bm{x}_i+\delta t \bm{v}_i)}-
    s^\alpha_ie^{-i\bm{q}\cdot\bm{x}_i}
    \Bigr)\\
    \partial_t \rho^\alpha_{\bm{q}} 
    &=
    \lim_{\delta t\rightarrow 0}
    \Bigl(
    s^\alpha_i(e^{-i\bm{q}\cdot(\bm{x}_i+\delta t \bm{v}_i)}-e^{-i\bm{q}\cdot\bm{x}_i})\delta t^{-1}
    +
    \dot{s}^\alpha_ie^{-i\bm{q}\cdot\bm{x}_i}
    \Bigr)\\
    &=\int_0^1d\lambda
    e^{-i(1-\lambda)\bm{q}\cdot\bm{x}_i}
    (-is_i^\alpha\bm{q}\cdot\bm{v}_i)
    e^{-i\lambda\bm{q}\cdot\bm{x}_i}
    +\dot{s}^\alpha_i
    e^{-i\bm{q}\cdot\bm{x}_i},
\end{align}
where in the last line we employed the Karplus-Schwinger construction~\cite{McKay2024}.
For the current operator, we thus obtain
\begin{align}
    \bm{j}^\alpha_{\bm{q}}
    &=\int_0^1d\lambda
    e^{-i(1-\lambda)\bm{q}\cdot\bm{x}_i}
    s_i^\alpha\bm{v}_i
    e^{-i\lambda\bm{q}\cdot\bm{x}_i}
    +i\dot{s}^\alpha_i
    (e^{-i\bm{q}\cdot\bm{x}_i}-e^{-i\bm{q}\cdot\bm{x}_i^0})\frac{\hat{\bm{q}}}{q}+\tilde{\bm{j}}^\alpha_{\bm{q}},
\end{align}
where $\bm{x}^0_i$ is the origin of the unit cell containing particle $i$, so that $\tilde{\bm{j}}^\alpha_{\bm{q}}=i\dot{s}^\alpha_i    \frac{\hat{\bm{q}}}{q}e^{-i\bm{q}\cdot\bm{x}_i^0}$ is a global offset on the current which reflects the well-known non-uniqueness of spin currents in the absence of boundary conditions~\cite{shi2006proper,2010AdPhySonin}. In the steady state of a homogeneous system, $\dot{s}^\alpha_i$ vanishes on average, which makes the spin current density $|\tilde{\bm{j}}^\alpha|$ subextensive. Therefore, in the thermodynamic limit  $|\tilde{\bm{j}}^\alpha|/|\bm{j}^\alpha|$ goes to zero.
Taking $\bm{q}\rightarrow 0$, we thus obtain the usual result for the conserved spin current, \emph{up to displacements of the unit cell origin},
\begin{align}
    \bm{j}^\alpha_{\bm{q=0}}
    &=s_i^\alpha \bm{v}_i
    +\dot{s}^\alpha_i
    (\bm{x}_i-\bm{x}^0_i)\\
    &=\partial_t(s_i^\alpha(t) \bm{x}_i(t))-
    \dot{s}^\alpha_i
    \bm{x}_i
    +\dot{s}^\alpha_i
    (\bm{x}_i-\bm{x}^0_i)\\
    &=\partial_t(s_i^\alpha(t) \bm{x}_i(t))
    -\dot{s}^\alpha_i
    \bm{x}^0_i\\
    &=\partial_t\bigl(s_i^\alpha(t) (\bm{x}_i(t)-\bm{x}^0_i)\bigr)
    .\label{app_eq_eff_spin}
\end{align}
Here, $\bm{x}^0_i$ signifies that the exponent of $e^{-i\bm{q}\cdot\bm{x}_i}$ is only defined up to a phase of $2\pi$, which means that $\bm{x}_i$ denotes an offset from the unit cell origin, which remains true even after expanding for small $\bm{q}$. We also emphasize that inside the explicit time derivative, both $\bm{x}_i$ and $s^\alpha_i$ carry a time dependence in the Heisenberg picture, whereas the global offset $\bm{x}^0_i$ does not. 
Clearly, Eq.~\eqref{app_eq_eff_spin} is the time derivative of the effective spin polarization [Eq.~(3) of the main text].
Since $\bm{x}^0_i$ is a pure intraband quantity, one can simplify this expression further
in terms of the time derivative of the shift vector and the charge polarization $\Delta_{i,nn}=\bm{x}^{\mathrm{diag}}_{i,nn}-\bm{x}^0_{i,nn}$, where $\bm{x}^{\mathrm{diag}}_{i,nn}$ is the intraband Berry connection,
\begin{align}
    (\bm{j}^\alpha)_{nm}
    &=\partial_t\bigl(s_i^\alpha(t) (\bm{x}_i(t)-\bm{x}^{\mathrm{diag}}_i(t))\bigr)_{nm}+\partial_t\bigl(s_i^\alpha(t) (\bm{x}^{\mathrm{diag}}_i(t)-\bm{x}^0_i)\bigr)_{nm}\\
    &=\partial_t(\mathcal{S}^\alpha(t))_{nm}+\partial_t\bigl(s_{i,nn}^\alpha(t) (\bm{x}^{\mathrm{diag}}_{i,nn}(t)-\bm{x}^0_{i,nn})\bigr)_{nm}\\
    &=\partial_t(\mathcal{S}^\alpha(t))_{nm}
    +\dot{s}_{i,nm}^\alpha (\bm{x}^{\mathrm{diag}}_{i,nn}-\bm{x}^0_{i,nn})
    +s_{i,nn}^\alpha \bm{v}_{i,nn}\delta_{nm}\\
    &=\partial_t(\mathcal{S}^\alpha(t))_{nm}+\dot{s}_{i,nm}^\alpha\Delta_{i,nn}+s_{i,nn}^\alpha \bm{v}_{i,nn}\delta_{nm}
    .\label{app:eq_intraband}
\end{align}
For convenience we have explicitly written out the nonzero matrix elements, and we used that the interband current is created from the intraband polarization matrix elements.
Since only the off-diagonal matrix elements of $\bm{j}^\alpha$ enter in the Kubo formula for the SHC, the intraband velocity in Eq.~\eqref{app:eq_intraband} drops out of the transverse response. However, we caution that $s_{i,nn}^\alpha \bm{v}^0_{i,nn}\delta_{nm}$ will indeed contribute to the longitudinal conserved spin current.
Secondly, Eq.~\eqref{app:eq_intraband} contains the term $\dot{s}_{i,nm}^\alpha\Delta_{i,nn}$, which can in principle be nonzero. However, in the homogeneous bulk, all unit cell choices are indistinguishable, which means that any current associated with $\dot{s}_{i,nm}^\alpha\Delta_{i,nn}$ originates from a specific boundary termination of the system. As it is well-documented that microscopic details of the boundary can change the SHC dramatically~\cite{shitade2022spin,2010PhRvBsonin}, we do not attempt to evaluate such a term in isolation. Therefore, in the main text we only briefly mention the associated conductivity, which can be removed by a shift of the unit cell origin.

In summary, the spin-weighted position operator as introduced in the semiclassical expectation value $\frac{d}{2dt}\{\hat r,\hat s^\alpha\}$ should not mistakenly be identified as a global spin-weighted position, but instead implemented as shown in Eq.~(3) of the main text as far as it concerns the SHC, whereas the complete Eq.~\eqref{app:eq_intraband} should be used when calculating the longitudinal spin conductivity.

\section{Appendix D. Different spin Hall conductivities for spin current.}
Berry connection, position operator, and velocity operator in semiclassics are related to each other by the following relation,
\begin{align} \label{eq:standard_trick}
    \mathcal{A}_{\mu, mn}(\mathbf{k}) = \langle m(\mathbf{k})|i\partial_{\mu} n(\mathbf{k})\rangle= \frac{-i\left\langle m(\mathbf{k})\left|\partial_{\mu} H(\mathbf{k})\right| n(\mathbf{k})\right\rangle}{\left(\varepsilon_{m}(\mathbf{k})-\varepsilon_n(\mathbf{k})\right)}  =  \frac{-i\hbar v_{\mu,mn}}{\left(\varepsilon_{m}(\mathbf{k})-\varepsilon_n(\mathbf{k})\right)},
\end{align}
where $H(\mathbf{k})| u_n(\mathbf{k})\rangle= \varepsilon_n(\mathbf{k})| u_n(\mathbf{k})\rangle$ and $\partial_\mu = \partial_{k_\mu}$.

\subsection{Conventional formula:}
The most common way to describe the SHE is by using the conventional formula of SHC, defined as~\cite{2019PhRvBRyoo}
\begin{align} \label{eq:conv_shc}
\sigma_{xy}^z= & \frac{e\hbar}{2} \int_{\bm{k}}\!\!
     \mathrm{Im} \biggl[ \sum_{\substack{ n,l \\m\neq n }}\!(f_n - f_m) \frac{\{ s^z_{nl} v^x_{lm} + v^x_{nl}  s^z_{lm}\}  v^y_{mn} }{\left(\varepsilon_{n}-\varepsilon_m\right)^2 }  \biggr] \\
    =& e\hbar \int_{\bm{k}}\!\!
     \mathrm{Im} \biggl[ \sum_{\substack{n \in \mathrm{occ} \\ m\in \mathrm{unocc}\\ l\in \mathrm{all}} }\! \frac{\{ s^z_{nl} v^x_{lm} + v^x_{nl}  s^z_{lm}\}  v^y_{mn} }{\left(\varepsilon_{n}-\varepsilon_m\right)^2 }  \biggr].
\end{align}
Here, $\eta$ is the regularization parameter, which for numerical simulations should be larger than the $k$-mesh energy resolution, $\eta>1/N_{mesh}$.
The Spin Berry curvature (SBC) in this description has several unresolved issues. First of all, if we try to rewrite it in terms of quantum geometric objects, we will find that in addition to the Berry connection, there remains an explicit dependence on ratios of the dispersion,
\begin{align} \label{conv_sbc}
\Omega_{n,\mu\nu}^\alpha
=&\operatorname{Im}\sum_{m\neq n}
\biggl[
\sum_{l\neq m}
s^\alpha_{nl}
\mathcal A_{\mu,lm}\mathcal A_{\nu,mn}
\frac{\varepsilon_l-\varepsilon_m}
{\varepsilon_n-\varepsilon_m}\\
&+
\sum_{l\neq n}
\mathcal A_{\mu,nl}s^\alpha_{lm}
\mathcal A_{\nu,mn}
\frac{\varepsilon_n-\varepsilon_l}
{\varepsilon_n-\varepsilon_m}\\
&-
i s^\alpha_{nm}\mathcal A_{\nu,mn}
\frac{\partial_\mu(\varepsilon_n+\varepsilon_m)}
{\varepsilon_n-\varepsilon_m}
\biggr].
\end{align}
Note that $\mathcal{A}_{\mu,lm} = \langle l(\bm{k}) | i\partial_{\mu} | m (\bm{k}) \rangle$ is the Berry connection and $s^\alpha_{nl} = \langle n(\bm{k}) | s^\alpha | l (\bm{k}) \rangle$ is the spin projection operator inside of bracket of Bloch wave functions. Rewriting the conventional spin Berry curvature in terms of Berry connections reveals an explicit dependence on energy-difference ratios and band velocities. Consequently, the conventional spin Hall conductivity generally cannot be expressed solely in terms of the occupied-state projector and its momentum derivatives. It therefore constitutes a mixed geometric–dynamical response function~\cite{Verma2025}.

\subsection{Previous suggestions for the conserved SHC}

Ref. \cite{xiao2021conserved, 2024PhRvRPan} first suggested the Abelian formulation for SHC, which can be written as,
\begin{align}
\sigma_{xy}^z= & e\hbar
    \int_{\bm{k}}
    f_n \mathrm{Im} \biggl[ \sum_{n, m\neq n }\; \frac{ s^z_{nn} \{v^x_{nm} v^y_{mn} - v^y_{nm} v^x_{mn}\}}{\left(\varepsilon_{n}-\varepsilon_m\right)^2 }  \biggr]
\end{align}
Afterwards, in Ref. \cite{2024PhRvRPan}, the non-Abelian form was suggested:
\begin{align}
\sigma_{xy}^\alpha= & -\frac{e}{\hbar}
    \int_{\bm{k}}
    f(\varepsilon) \operatorname{Tr}\biggl[ s^\alpha F_{xy} \biggr]
\end{align}
where $F_{xy} = i \sum_{m \neq\left\{l, l^\prime\right\}}\big(\left(\mathcal{A}_x\right)_{\ell m}\left(\mathcal{A}_y\right)_{m \ell^{\prime}}-\left(\mathcal{A}_y\right)_{\ell m}\left(\mathcal{A}_x\right)_{m \ell^{\prime}}\big)$ which matches our result in the insulator.
The formula from Ref.~\cite{liu2023topological} suggests writing the spin hall conductivity through the summation over the unoccupied states,
\begin{align}
\sigma_{xy}^z= & -e\hbar
    \int_{\bm{k}}
    f_n \mathrm{Im} \biggl[ \sum_{ m\neq n }\; \frac{ s^z_{mm} \{v^x_{nm} v^y_{mn} - v^y_{nm} v^x_{mn}\}}{\left(\varepsilon_{n}-\varepsilon_m\right)^2 }  \biggr]
\end{align}
which is a valid approach in the case Abelian system with an insulator gap over the whole BZ.

Ref.\cite{shitade2022spin} used Kubo's formula and the $ q$-splitting technique to find the spin torque conductivity. They started from the response of $\langle \dot{\hat{s}} \rangle$ on the electromagnetic field:
\begin{align}
\chi_{\dot{ \hat{s}} \hat{J}^j}^{\mathrm{R}}(\Omega, \boldsymbol{Q}) & =e \sum_{n m} \int \frac{d^d k}{(2 \pi)^d}\left\langle n\left(\boldsymbol{k}_{-}\right)\right| \dot{ \hat{s}}\left|m\left(\boldsymbol{k}_{+}\right)\right\rangle\left\langle m\left(\boldsymbol{k}_{+}\right)\right| \hat{v}^j(\boldsymbol{k} ; \boldsymbol{Q})\left|n\left(\boldsymbol{k}_{-}\right)\right\rangle \frac{f\left(\varepsilon_n\left(\boldsymbol{k}_{-}\right)\right)-f\left(\varepsilon_m\left(\boldsymbol{k}_{+}\right)\right)}{\hbar \Omega+\varepsilon_n\left(\boldsymbol{k}_{-}\right)-\varepsilon_m\left(\boldsymbol{k}_{+}\right)+i \eta}.
\end{align}
where $\bm{k}^{\pm} = \bm{k} \pm \bm{Q}/2$, $\chi_{\dot{ \hat{s}} \hat{J}^j}^{\mathrm{R}}(\Omega, \boldsymbol{Q})$ is frequency dependent response on the non-uniform electromagnetic field. After Ref.~\cite{shitade2022spin} takes a static limit and uniform limits to obtain the conductivity for the torque term $\sigma_{\hat{J}_{i}^{torq} \hat{J}_j} = i\frac{\partial}{\partial Q_i}(-i \Omega^{-1}[\chi_{\dot{ \hat{s}} \hat{J}_j}^{\mathrm{R}}(\Omega, \boldsymbol{Q}) - \chi_{\dot{ \hat{s}} \hat{J}_j}^{\mathrm{R}}(0, \boldsymbol{Q}) |_{\Omega =0}])|_{\boldsymbol{Q}=0}$. The key difference of this approach from our Eq.~\eqref{eq:kubo_time_domain} is in the assumption of a nonuniform electromagnetic field and taking the limits in a different order. Our approach implies taking $\boldsymbol{Q} \rightarrow0$ first and then working with the $\Omega$ series. Ref.~\cite{shitade2022spin} resolves more components of the spin density response $\chi_{\dot{ \hat{s}} \hat{J}_j}^{\mathrm{R}}(\Omega, \boldsymbol{Q})$ After adding the conventional component of SHC to the torque spin conductivity $\sigma_{\hat{J}_{i}^{torq} \hat{J}_j}$, the final expression for the spin-conserved conductivity is:
\begin{subequations}\label{appx:tatara_result}
\begin{align}
\sigma_s^{x y} & =\frac{e}{\hbar} \sum_n \int \frac{d^2 k}{(2 \pi)^2}\left[s_n^y \partial_{k_x} \epsilon_n f^{\prime}\left(\epsilon_n\right)+\epsilon^{x y k} b_{n z k}f\left(\epsilon_n\right)\right], \label{appx:tatara_result-a}\\
s_n^y & =\frac{i}{2}\left[\left\langle n\left|s_z Q_n\right| \partial_{k_y} n\right\rangle-\text { c.c. }\right], \quad Q_n=1-\left|n\right\rangle\left\langle n\right| 
\label{appx:tatara_result-b}\\
\epsilon^{x y k} b_{n z k} & =\frac{i}{2}\left[\left\langle\partial_{k_x} n\left|Q_n\left[s_z +\left\langle n\left|s_z\right| n\right\rangle\right]Q_n \right | \partial_{k_y} n\right\rangle-\text { c.c. }\right] \label{appx:tatara_result-c} \\
& -\frac{i}{2} \sum_{m \neq n} \frac{\left.\left\langle n\left|s_z\right| m\right\rangle\left[\left\langle m\right|\left(\partial_{k_x} \epsilon_n+\hbar v_x\right) Q_n\right)\left|\partial_{k_y} n\right\rangle-(x \leftrightarrow y)\right]- \text { c.c. }}{\epsilon_n-\epsilon_m}. \label{appx:tatara_result-d}
\end{align}
\end{subequations}
This expression can be rewritten through projectors $P_n = |n \rangle \langle n|$, $Q_n = 1-P_n$ and quantum geometry objects:
\begin{equation} \label{appx:tatara_qg}
\begin{aligned}
\sigma_{\mu\nu}^{H,\alpha}
={}&
\frac{e}{2\hbar}
\sum_{n \in occ}\int\frac{d^2 k}{(2\pi)^2}f'(\epsilon_n)\partial_\mu \epsilon_n
g^n_{\lambda\nu}
\\[2mm]
&-\frac{e}{2\hbar} \sum_{n \in occ}
\int_k \frac{dk}{(2\pi)^2}
\operatorname{Tr}\!\left[
(P_n s^\alpha P_n-Q_ns^\alpha Q_n)\mathscr F_{\mu\nu}
\right]
\\[2mm]
&-\frac e2 \sum_{n \in occ}
\int_k \frac{dk}{(2\pi)^2}
\operatorname{Tr}\!\left[
(P_n v_\mu P_n-Q_n v_\mu Q_n)\mathscr F_{b\nu}
-
(P_n v_\nu P_n-Q_n v_\nu Q_n)\mathscr F_{b\mu}
\right].
\end{aligned}
\end{equation}
where $g^n_{\lambda\nu} = \operatorname{ReTr}
 [P_n(\partial_\lambda P_n)(\partial_\nu P_n)] = g^\alpha_{n,\nu}$ is a Zeeman quantum metric mentioned before, $
\mathscr F_{AB}=i[\partial_AP_n,\partial_BP_n]$ is Berry curvature for two space parameters $A$ and $B$, $
\partial_bP_n=
\sum_{\substack{\\m\neq n}}
\frac{P_n s^\alpha P_m+P_m s^\alpha P_n}{\epsilon_m-\epsilon_n}$ is physical Zeeman derivative for $H(k,b)=H(k)-bS$ and $\mathscr F_{b\mu}$ is the Zeeman perturbation mixed curvature. The first line of Eq.~\eqref{appx:tatara_qg} represents a Fermi-surface contribution that is structurally similar to the Rashba–Edelstein response. The difference is that the conventional Edelstein effect arises from the electric-field-induced redistribution of momentum-dependent spin expectation values. The Fermi-surface term in Eq.~\eqref{appx:tatara_qg} corresponds to the redistribution of spin dipole moments, encoded in the mixed spin-rotation–momentum quantum metric $g^n_{\lambda\nu}$. The second line of Eq.~ \eqref{appx:tatara_qg} corresponds to the spin-weighted Berry curvature for one occupied band, as shown in Figure~\ref{fig_appx:fig1}a, while the other terms arise from the spatial dispersion of the response function.

\begin{table*}[ht]
    \centering
    \caption{Classification of different approaches to spin-current theory.}
    \label{tab:spin-current-classification}
    
    \renewcommand{\arraystretch}{1.35}
    \setlength{\tabcolsep}{3pt}

    \begin{tabular}{
        >{\raggedright\arraybackslash}p{2.0cm}
        *{7}{>{\centering\arraybackslash}p{1.7cm}}
    }
        \toprule
        \multirow{2}{*}{\textbf{Approach}}
        & \multicolumn{2}{c}{\textbf{Current}}
        & \multicolumn{3}{c}{\textbf{Method}}
        & \multicolumn{2}{c}{\textbf{Gauge structure}} \\
        
        \cmidrule(lr){2-3}
        \cmidrule(lr){4-6}
        \cmidrule(lr){7-8}

        &
        \textbf{Conv.} &
        \textbf{Cons.} &
        \makecell{\textbf{Semi-}\\\textbf{classical}} &
        \textbf{Kubo} &
        \makecell{\textbf{Quantum}\\\textbf{geometry}} &
        \textbf{Abelian} &
        \textbf{Non-Abelian} \\
        \midrule
        Ref.~\cite{2024PhRvRPan}
        & \yes & \yes & \yes & \no  & \no  & \yes & \yes \\
        Ref.~\cite{liu2023topological}
        & \no  & \yes & \yes & \no  & \no  & \yes & \no  \\
        Ref.~\cite{shitade2022spin}
        & \yes & \yes & \no  & \yes & \no  & \yes & \no  \\
        Ref.~\cite{2025PhRvLXiang}
        & \yes & \no  & \no  & \no  & \yes & \yes & \yes \\
        This paper
        & \no  & \yes & \no  & \yes & \yes & \yes & \yes \\
        \bottomrule
    \end{tabular}
\end{table*}

\begin{figure}[h!]
\includegraphics[width=0.5\linewidth]{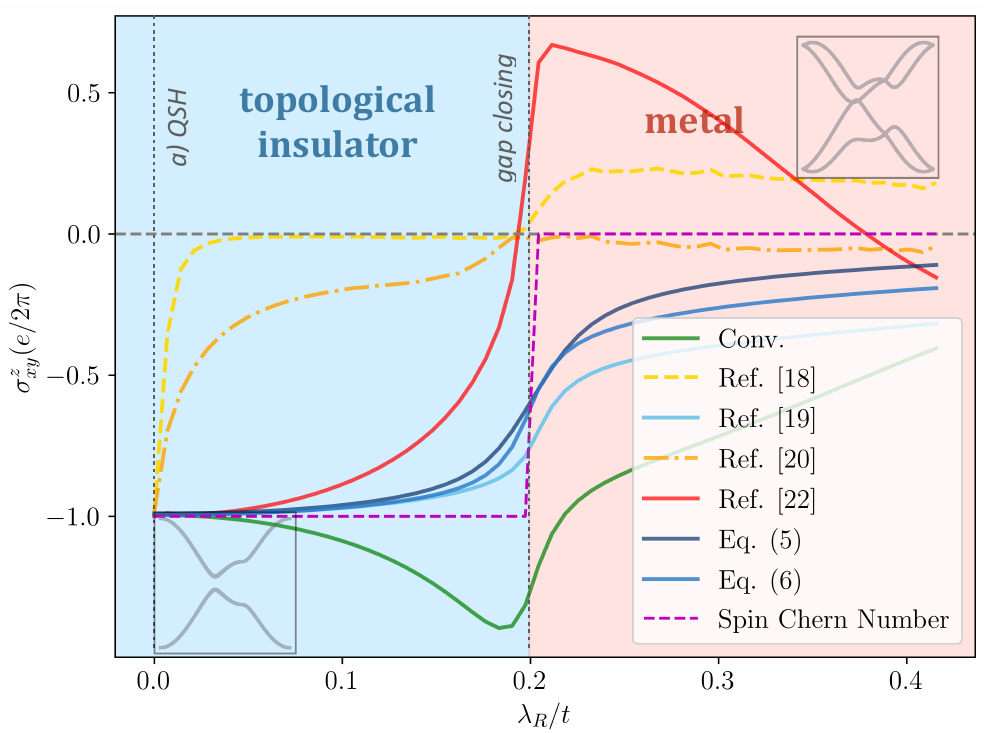}
\caption{ \label{fig_appx:fig2}  SHCs as a function of the Rashba force $\lambda_R/t$ in the hexagonal model. The model parameters: $\lambda_{KM} = 0.06t, m = 0.025t$. The green curve corresponds to the conventional definition of spin conductivity, the red curve employs the definition of Ref.~\cite{shitade2022spin}, the yellow curve employs the definition of Ref.~~\cite{xiao2021conserved}, the gold curve employs the definition of Ref.~\cite{liu2023topological}, the dashed purple curve corresponds to the Spin Chern number \cite{2009PhRvBProdan, 2024NatCoLin} and the blue curves corresponds to our result defined in Eq.~(5), Eq.~(6) and~\cite{2024PhRvRPan}. A few representative band structures along the $\Gamma-K-M-\Gamma$ k-path in the insulator and the metal regimes are shown above the phase diagram. }
\end{figure}

Figure~\ref{fig_appx:fig2} and Table~\ref{tab:spin-current-classification} provide a direct comparison of the approaches discussed above and highlight the violation of criterion (iii). It shows the continuous evolution of the spin Hall conductivities across the topological gap. In particular, the conventional spin Hall conductivity clearly violates the quantized bound as the Rashba coupling strength is increased, indicating that it does not satisfy the proposed criterion.

\subsection{Equivalence of conventional and conserved approaches when spin is conserved}

In this section, we will show that our main result for the SHC [Eq.~(5) of the main text] and the conventional one [Eq.~\eqref{eq:conv_shc}] are the same in the limit where spin is conserved. Since \(s^\alpha\) and \(H\) commute, we can choose a common eigenbasis in which $s^\alpha_{nl}=s^\alpha_n\delta_{nl}$. The conserved conductivity then becomes
\begin{align} \label{appx:main_conserved_case}
    \sigma^{\alpha,\mathrm{cons}}_{\mu\nu}=\frac{e}{2\hbar}\int_{\boldsymbol k}
\sum_{n\ne m}f_{nm} (s^\alpha_n+s^\alpha_m)
\operatorname{Im}
\left[
\mathcal A_{\mu,nm}\mathcal A_{\nu,mn}
\right]=
\frac{e\hbar}{2}\int_{\boldsymbol k}
\sum_{n\ne m}f_{nm}
\frac{(s^\alpha_n+s^\alpha_m)
\operatorname{Im}[v_{\mu,nm}v_{\nu,mn}]}
{(\varepsilon_n-\varepsilon_m)^2}
\end{align}
Similarly, the conventional spin-current matrix element reduces to
$\{s^\alpha,v_\mu\}_{nm}=\sum_l
(s^\alpha_{nl}v_{\mu,lm}
+v_{\mu,nl}s^\alpha_{lm})=(s^\alpha_n+s^\alpha_m)v_{\mu,nm}$,
which after substitution in the conventional formula reproduces Eq.~\eqref{appx:main_conserved_case}. So, these two formulas are the same in the spin-conserved case.

\section{Appendix E. Spin Projectors and Spin Chern Number}
We report how the spin Chern number can be calculated, based on Refs.~\cite{2024NatCoLin, 2009PhRvBProdan}. In the general case, $H$ ($\hat{\tilde{E}}_{\mathrm{occ}}= U^\dagger H U$) and $\tilde{s}^\alpha$ ($=U^\dagger s^\alpha U$) do not commute. This means that if we diagonalize the spin-up and spin-down parts of the Hamiltonian separately, the wave functions will typically not be orthogonal. However, orthogonality can be restored by a unitary rotation. 
The information about this unitary rotation can be restored from $Ps^\alpha P$ diagonalization, where $P$ is the projector on the occupied states,
\begin{align}
Ps^\alpha P =U U^\dagger s^\alpha UU^\dagger =U \tilde{s}U^\dagger= U V\bar{\tilde{s}}V^\dagger U^\dagger = \Psi \hat{\tilde{S}} \Psi^\dagger ,
\end{align}
where $\bar{\tilde{s}}$ is the diagonal matrix of eigenvalues and $\Psi=UV$ is now a unitary transformation which connects the diagonal basis of $H$ with the diagonal basis of the overlap matrix. The eigenvalues $\bar{\tilde{s}}$ can be split into two parts according to their sign:
$$
Ps^\alpha P = s^+ \Psi^+ \Psi^{+\dagger}+s^-\Psi^-\Psi^{-\dagger}= s^+ P^++s^-P^-
$$
where $P^+ = \Psi^+ \Psi^{+\dagger} $ and $P^-=\Psi^- \Psi^{-\dagger}$ are projectors corresponding to positive $s^+$ and negative $s^-$ eigenvalues of the spin overlap matrix. This construction gives us the definition of a new wave function for spin projections $s^+$ and $s^-$:
\begin{equation} \label{eq:spin_wave_func}
    \Psi^+ = UV^+, \quad \Psi^-=UV^-
\end{equation}
The Spin Chern number can be defined through these projectors as:
\begin{equation}
C^{ \pm}=\frac{1}{2 \pi i} \int d \mathbf{k} \operatorname{Tr}\left(\varepsilon_{\mu \nu}P_{ \pm}(\mathbf{k}) \partial_{k_\mu} P_{ \pm}(\mathbf{k})\partial_{k_\nu} P_{ \pm}(\mathbf{k})\right)
\end{equation}
To numerically calculate this Spin Chern Number for Fig.~\ref{fig_appx:fig2}, we used the method from Ref.~\cite{2005JPSJFukui}. Namely, for the wave functions defined in Eq.~\eqref{eq:spin_wave_func}, in the case when spin is not conserved it is,
\begin{align}
    C &= \frac{1}{2 \pi i} \sum_{\ell} \tilde{F}_{\mu \nu}\left(k_{\ell}\right) \\
    \tilde{F}_{\mu \nu}\left(k_{\ell}\right) &= \ln U_1\left(k_{\ell}\right) U_2\left(k_{\ell}+\hat{e}_\mu\right) U_1\left(k_{\ell}+\hat{e}_\nu\right)^{-1} U_2\left(k_{\ell}\right)^{-1}
\shortintertext{where $\hat{e}_\mu$ and $\hat{e}_\nu$ are the vectors corresponding to two different directions and $U_i$ is defined as,}
  U_{i}\left(k_{\ell}\right) &=\left\langle n(k_{\ell}) |n(k_{\ell}+\hat{e}_i)\right\rangle / 
    \left|\left\langle n(k_{\ell}) \mid n(k_{\ell}+\hat{e}_i)\right\rangle\right|.
\end{align}
For our purposes, we replace the generic state vector $|n(k_l)\rangle$ by our constructed wavefunctions $\Psi^+$ and $\Psi^-$ for spin Chern numbers $C^+$ and $C^-$, respectively.

\section{Appendix F. Kane-Mele-Rashba Model.}
For the toy-model calculations presented in Fig.~1 of the main text and Fig.~\ref{fig_appx:fig2}, we used the standard Kane-Mele-Rashba model, composed of the terms
\begin{equation}
H=H_t+H_{\mathrm{\nu}}+H_{\mathrm{KM}}+H_{\mathrm{R}}.
\end{equation}
$H_t$ represents the nearest neighbor hopping term of electrons in the honeycomb structure, $H_\nu$ is the sublattice potential, $\mathcal{H}_{\mathrm{KM}}$ is a spin-orbit coupling of Kane-Mele type, which does not mix the spin up and subspaces of the Hamiltonian, but mix spin and orbital degree of freedom, $\mathcal{H}_{\mathrm{R}}$ is a spin-orbit coupling of Rashba type, which actually mixes the spin up and subspaces of the Hamiltonian, causing non conservation
\begin{align}
H_t & =t_0 \sum_{s=\uparrow, \downarrow}\sum_{\langle i, j\rangle}\left(a_{i,s}^{\dagger} b_{j,s}+b_{j,s}^{\dagger} a_{i, s}\right) \\
H_v & =\lambda_v \sum_{s=\uparrow, \downarrow} \sum_i\left(a_{i,s}^{\dagger} a_{i,s}-b_{i,s}^{\dagger} b_{i,s}\right) \\
H_{\mathrm{KM}} & =-i \lambda_{\mathrm{SO}} \sum_{\langle\langle i, j\rangle\rangle} \nu_{i j} a_i^{\dagger} s_z a_j-i \lambda_{\mathrm{SO}} \sum_{\langle\langle i, j\rangle\rangle} \nu_{i j} b_i^{\dagger} s_z b_j \\
H_{\mathrm{R}} & =-i \lambda_{\mathrm{R}} \sum_{\langle i, j\rangle} a_i^{\dagger}\left(\boldsymbol{s} \times \boldsymbol{d}_{i j}\right) b_j-i \lambda_{\mathrm{R}} \sum_{\langle i, j\rangle} b_i^{\dagger}\left(\boldsymbol{s} \times \boldsymbol{d}_{i j}\right) a_j,
\end{align}
where $a_{i \uparrow}, a_{i, \downarrow}$ and $b_{i \uparrow}, b_{i, \downarrow}$ are the annihilation operators of electrons on sublattices A and B with spin-up and -down components, $\nu_{ij} = \operatorname{sign}(\boldsymbol{d}_{1} \times \boldsymbol{d}_{2}) $ where $\boldsymbol{d}_{1}$ and $\boldsymbol{d}_{2}$ are unit vectors along the two bonds that the electron traverses when hopping from the site $j$ to the next nearest neighbor $i$, $\boldsymbol{d}_{ij}$ is the unity vector along the direction connecting site $i$ to site $j$. This model is TR symmetric, has well-split controllable parameters to bridge from quantized, topological SHE to the generic non-quantized SHE. For the paper simulations presented in Fig.~1 and 4, we fixed $t_0=-1$, $\lambda_{\nu} = 0.025 t_0$, $\lambda_{\mathrm{KM}} = 0.06 t_0$, $\lambda_{\mathrm{R}}$ takes the values from $0$ up to $4\sqrt{3}\lambda_{KM}$.

\section{Appendix G. DFT calculations}
The spin Hall conductivity is evaluated by employing the tight-binding Hamiltonians, which are extracted from the density functional theory (DFT) calculations for all materials. The DFT calculation was performed with the Vienna ab initio simulation package (VASP) with a projector augmented wave (PAW) potential \cite{1996PhRvBKresse, 1999PhRvBKresse}. Exchange–correlation effects were treated within the generalized gradient approximation (GGA) using the Perdew-Burke-Ernzerhof (PBE) functional \cite{1996PhRvLPerdew}. The cut-off energy for the plane-wave expansion is set to $300$ eV for Pt and $400$ eV for TaAs. $k$-meshes of 10$\times$10$\times$10 and 12$\times$12$\times$12 are used to sample the Brillouin zones (BZ) of the Pt and TaAs, respectively. The tight-binding Hamiltonians of all materials are extracted via the maximally localized Wannier functions using the VASP2WANNIER90 code \cite{1997PhRvBMarzari}. To calculate the SHC, the momentum integration was done with a $k$-mesh of $100\times100\times100$, which reliably captures the Fermi surface topology. 

\begin{figure}[h!]
\includegraphics[width=1\linewidth]{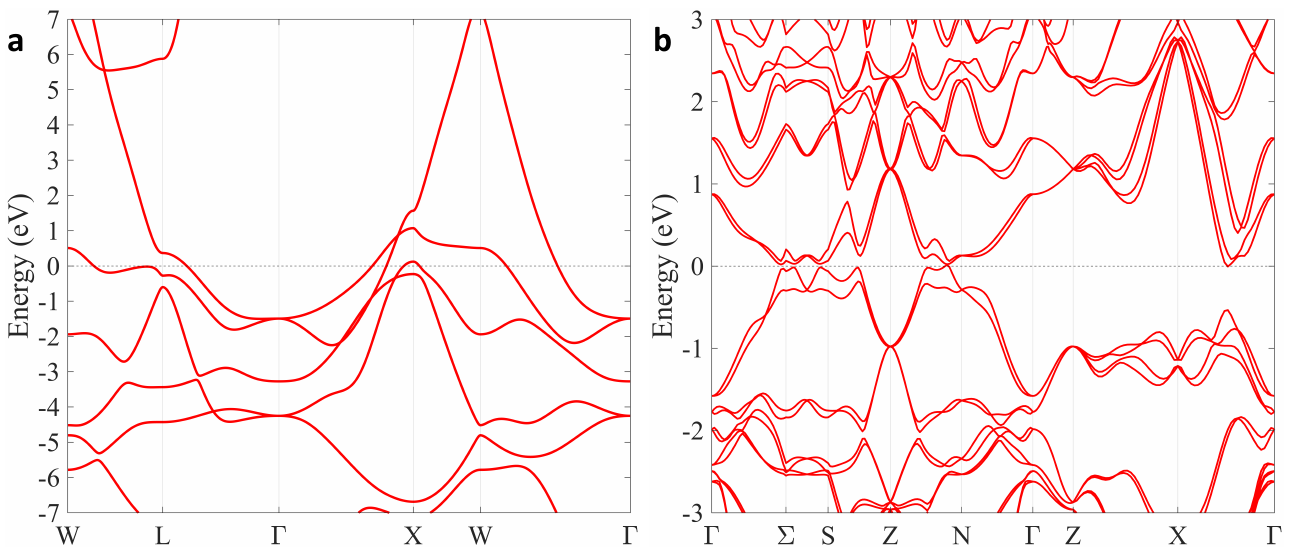}
\caption{ \label{fig_appx:fig3} Bulk band structures from the DFT calculations for (a) Pt and (b) TaAs with SOC. }
\end{figure}

\end{document}